\documentclass[11pt,a4paper]{article}
\usepackage[margin=2.3cm]{geometry}
\usepackage{amsmath,amssymb}
\usepackage{booktabs,array}
\usepackage{graphicx}
\usepackage[version=4]{mhchem}
\usepackage[numbers,sort&compress]{natbib}
\usepackage{float}
\usepackage[colorlinks=true,linkcolor=blue,citecolor=blue,urlcolor=blue]{hyperref}
\newcommand{\doi}[1]{(doi:\href{https://doi.org/#1}{#1})}
\graphicspath{{figures/}}
\input{si-xrefs}
\newcommand{\dataccess}[1]{\section*{Data accessibility}#1}
\newcommand{\aucontribute}[1]{\section*{Authors' contributions}#1}
\newcommand{\competing}[1]{\section*{Competing interests}#1}
\newcommand{\funding}[1]{\section*{Funding}#1}
\newcommand{\ack}[1]{\section*{Acknowledgements}#1}
\begin{document}

\title{Molecular-scale control of organic adsorption and mobility by clay basal-surface chemistry}

\author{%
Rixin Zhao$^{1,2,*}$,
Yaohui Xu$^{1,2}$,
H.~Chris Greenwell$^{3}$
and Valentina Erastova$^{4,*}$%
}

\date{}

\maketitle

\begin{center}
{\footnotesize
$^{1}$Hubei Key Laboratory of Petroleum Geochemistry and Environment, Yangtze University, Wuhan, Hubei, 430100, China\\
$^{2}$College of Resources and Environment, Yangtze University, Wuhan, Hubei, 430100, China\\
$^{3}$Department of Earth Sciences and Department of Chemistry, Durham University, Durham, DH1 3LE, United Kingdom\\
$^{4}$School of Chemistry, University of Edinburgh, David Brewster Road, Edinburgh, EH9 3FJ, United Kingdom\\[4pt]
$^{*}$Corresponding authors: Rixin Zhao (624023@yangtzeu.edu.cn) and Valentina Erastova (valentina.erastova@ed.ac.uk)
}
\end{center}

\begin{abstract}
\noindent
Clay minerals retain organic molecules in shales, soils and sediments, and adsorption amount is often taken as a measure of binding strength.
We use molecular dynamics simulations of ten oil components (four $n$-alkanes, two aromatics, an amine, a carboxylic acid and two asphaltenes) to test how sites on the clay basal surfaces control adsorption amount, binding mode and near-wall mobility.
Each component was simulated as a pure phase on the dehydrated basal surfaces of kaolinite, montmorillonite and illite at 323 K and 10 MPa, representing the limiting case of direct contact between an organic phase and clay.
Adsorption amounts of individual components differ between clays by up to 1.8-fold, yet the amount within 1.0 nm of the surface differs by no more than 12\%,
so the differences arise from how far ordered layering extends into the pore.
Surface sites set the binding mode: hydroxyls on the hydroxylated surface of kaolinite anchor polar head groups through hydrogen bonds, whereas on both 2:1 clays external cations bridge polar molecules and bind aromatic rings.
These cations are localised in the ditrigonal cavities of illite, where \ce{Ca^{2+}} acts as a fixed binding site, but migrate across montmorillonite.
For all components except stearic acid, Lennard-Jones (dispersion) contributions are similar on all surfaces, so differences in interaction energy between the clays arise from Coulomb interactions with these polar sites.
Near-wall benzene and polar molecules are strongly retarded on both 2:1 clays but retain 34--77\% of their pore-centre mobility on kaolinite.
We therefore suggest that assessing the retention and release of an organic phase in direct contact with clay requires both the extent of the adsorbed layers and the chemistry of the surface sites to be considered.
\end{abstract}


\section{Introduction}
\label{sec:intro}

Clay minerals are among the most surface-active minerals in fine-grained sedimentary rocks, soils, and sediments, and the organic molecules that adsorb onto them influence several subsurface energy and environmental processes. 
In shales, clays participate in the formation and cracking of kerogen and control the retention and migration of crude oil \cite{wuUnderstandingRoleClay2012, zhaoRevealingCrucialEffects2024, zhaoMolecularDynamicsQuantitative2024}; moreover, the organic carbon content of black shales is closely linked to mineral surface area \cite{kennedyMineralSurfaceControl2002, berthonneauEvolutionOrganoclayComposites2016, zhaoDifferentialAdsorptionClay2023}. 
During geological \ce{CO2} storage in depleted oil and gas reservoirs, adsorbed oil on rock surfaces can hinder contact between \ce{CO2} and minerals \cite{yangWaterImpactAdsorbed2024}. 
In soils, mineral association is a key factor in the long-term preservation of organic matter \cite{kleberMineralOrganicAssociations2015}, while the migration, retention, and remediation of petroleum hydrocarbons and aromatic contaminants depend on their adsorption at mineral interfaces \cite{awadAdsorptionOrganicPollutants2019, zhangApplicationsAtomicForce2022, chenAdsorptionBehaviorBenzene2023}. 
The molecules involved range from non-polar alkanes, through polar heteroatomic compounds bearing aromatic rings, amine, or carboxyl groups, to large fused-ring asphaltenes. 
Across these settings, the same question arises: how does the surface chemistry of a clay determine which organic molecules are retained at its interface, and how readily can they be released?

Studies in soil chemistry and petroleum geology have identified several mechanisms by which organic molecules bind to clay surfaces. 
Organic matter can associate with clays through cation exchange, cation bridging, ligand exchange, hydrogen bonding and van der Waals interactions \cite{kleberMineralOrganicAssociations2015,wuUnderstandingRoleClay2012}.
The $\pi$ electrons of aromatic rings can also form cation--$\pi$ interactions with exchangeable surface cations, a mechanism invoked in environmental chemistry to explain the adsorption of polycyclic aromatic hydrocarbons onto mineral surfaces \cite{zhuCationPiBonding2004, kleberMineralOrganicAssociations2015}. 
Which mechanism dominates depends on both the properties of the molecule itself, such as its functional groups, and the nature of the clay basal surface. 
The basal surfaces of the common clay minerals, such as kaolinite, montmorillonite and illite, differ markedly because of differences in exposed hydroxyl groups and in the location and strength of layer charge \cite{guptaSurfaceForceMeasurements2010, spositoSurfaceGeochemistryClay1999, liuAcidbasePropertiesKaolinite2018}. 
While these proposed mechanisms explain how organic molecules can bind to clays, it remains unclear which mechanism actually governs the binding of different functional groups across distinct basal surfaces, or whether this binding mode controls the extent of adsorption.

Experimental studies demonstrate that organic adsorption depends strongly on both mineral type and molecular structure.
For instance, the vapour adsorption order of several hydrocarbons can be reversed between clays \cite{zhangAdsorptionPropertiesHydrocarbons2017}, the organic matter adsorbed by illite and kaolinite differs in amount and composition \cite{weiFractionationNaturalAlgal2021}, and atomic force microscopy reveals that 
kaolinite adhesion increases progressively across saturates, aromatics, resins, and asphaltenes \cite{liuQuantitativeMeasurementInteraction2021}. 
Similarly, in shale oil evaluation, nuclear magnetic resonance and multistep pyrolysis distinguish adsorbed from free oil and so estimate the movable oil content \cite{zhangEvaluatingMicrodistributionAdsorbed2022,hutaoMovableOilContent2021}. 
However, these measurements provide only sample-averaged quantities, mean interaction forces, or bulk proportions; they cannot resolve the interfacial configuration, specific binding sites, or near-wall dynamics of individual molecules on distinct basal surfaces, leaving the underlying binding mechanisms unresolved.

Molecular dynamics (MD) simulations resolve interfacial structure, molecular orientation and interaction energies at the atomic scale, bridging macroscopic experiments and microscopic mechanisms \cite{panReviewClayWettability2020,zhaoRevealingCrucialEffects2024}. 
Previous simulations have shown that organic molecules adsorb in layers on the kaolinite (001) surface \cite{maMolecularDynamicsSimulation2019a}, polar molecules such as stearic acid adopt different configurations on the two basal surfaces of kaolinite \cite{tianUnderstandingModelCrude2018,zhaoRevealingCrucialEffects2024},  asphaltenes tend to lie parallel to the Na-montmorillonite surface \cite{zhangMolecularDynamicsInsight2022}, and that alkanes diffuse slowly in narrow montmorillonite pores \cite{wangMolecularDynamicsSimulation2016}. 
However, most of these studies examine a single clay and a limited set of molecules, making it difficult to compare conclusions across minerals.

Existing cross-mineral simulations have largely ranked clays by adsorption amount or interaction energy \cite{caoNanoscaleLiquidHydrocarbon2020, wangMolecularDynamicsInvestigation2024}, often treating adsorption amount as a direct proxy for adsorption strength.
Yet how a molecule binds to the surface, and its mobility once bound, also govern its potential for release. 
Whether binding mode and interfacial mobility are controlled by the same surface properties as adsorption amount has not yet been systematically compared across multiple clays and molecular classes under identical conditions.

Here, we use molecular dynamics simulations to address three key questions across the basal surfaces of kaolinite, montmorillonite, and illite: 
(i) how much organic matter adsorbs onto each clay (adsorption amount), 
(ii) how near-wall molecules bind to the surface (binding mode), 
and (iii) how readily bound molecules can move (mobility). 
To probe the role of functional groups, we select ten organic components: four $n$-alkanes, two aromatics, N,N-dimethyldodecylamine (DMDA) bearing a tertiary amine group, stearic acid (SA) bearing a carboxyl group, and two asphaltenes with and without heteroatoms.

Each component is simulated as a pure anhydrous phase in direct contact with the clay at 323 K and 10 MPa, yielding 30 systems under identical conditions. 
This dehydrated condition represents the limiting case found in oil-wet pores and zones impacted by non-aqueous phase liquids, where surface hydroxyls and compensating cations interact directly with organic molecules; it also provides a baseline reference for future assessments of water, salinity, and multicomponent mixtures. Finally, we systematically compare the adsorption amount and interfacial layering, first-layer orientation and adsorption sites, interaction energies, and near-wall mobility across all 30 systems.


\section{Molecular models and methods}
\label{sec:methods}

\subsection{Molecular models}
\label{sec:model}

\begin{figure}[H]
\centering\includegraphics[width=0.8\textwidth]{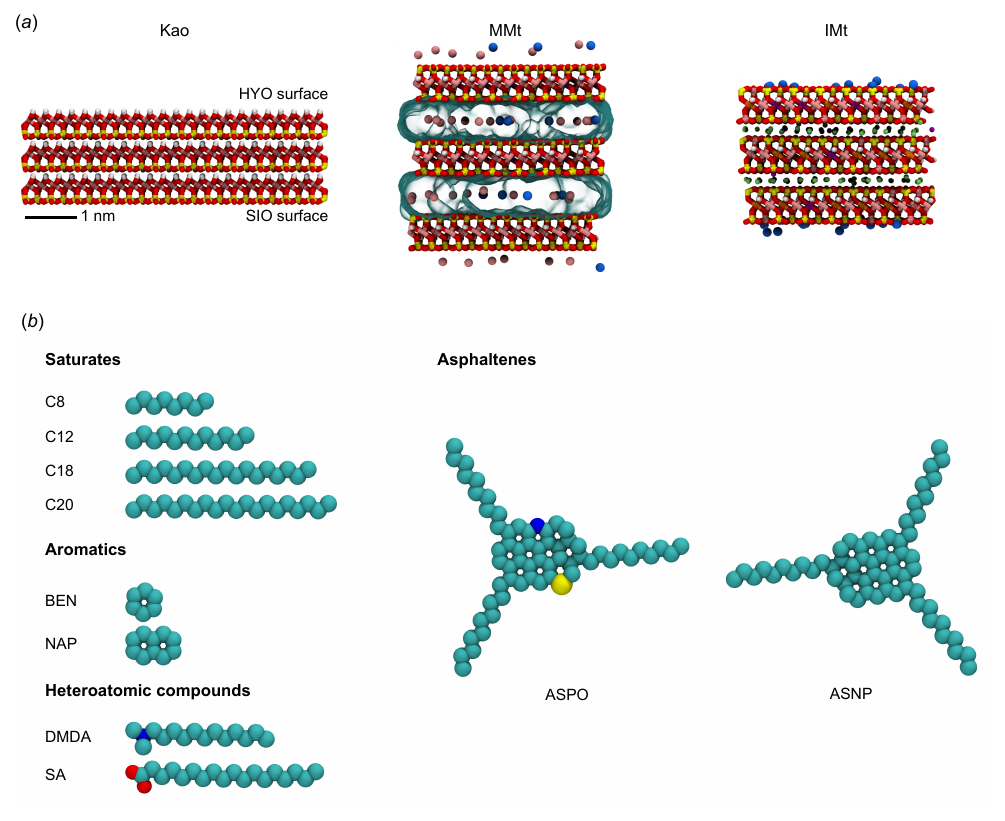}
\caption{Initial molecular models. (\textit{a}) Layer models of the three clays: the two sides of kaolinite (Kao) are the alumina octahedral surface (HYO) and the siloxane surface (SIO); montmorillonite (MMt) has octahedral substitution, hydrated interlayers and external surfaces compensated by \ce{Na+} and \ce{Ca^{2+}}; illite (IMt) has predominantly tetrahedral substitution, anhydrous interlayers containing mainly \ce{K+} and external surfaces compensated by \ce{Ca^{2+}}. Clay atoms: O -- red, H -- white, Si -- yellow, Al -- pink, Mg -- purple, Fe -- orange; cations: \ce{Na+} -- pink, \ce{Ca^{2+}} -- blue, \ce{K+} -- green; the interlayer water of MMt is shown as a transparent surface. (\textit{b}) Molecular structures of the ten oil components (hydrogen atoms omitted; C -- cyan, O -- red, N -- blue, S -- yellow).}
\label{fig:model}
\end{figure}

Slit-pore models were constructed for kaolinite (Kao), montmorillonite (MMt) and illite (IMt), which are common clay minerals in shales and soils with chemically different basal surfaces (Figure \ref{fig:model}\textit{a}).
Kaolinite is a 1:1 non-swelling clay in which each layer consists of one silica tetrahedral sheet and one alumina octahedral sheet, so that its two basal surfaces differ: the octahedral side exposes hydroxyls and is termed the hydroxylated surface (HYO), and the tetrahedral side is termed the siloxane surface (SIO) \cite{zhaoRevealingCrucialEffects2024}. 
The model used the ideal unit cell \ce{Al4Si4O10(OH)8}, with initial atomic coordinates from the American Mineralogist Crystal Structure Database \cite{Bish1993}, in $12\times7\times3$ unit cells with a basal area of about 6.23 nm $\times$ 6.30 nm. 
Under periodic boundary conditions, the HYO surface of the layer and the SIO surface of its adjacent periodic image enclose a slit pore. The HYO surface carries 12.8 hydroxyls per nm$^{2}$, and neither surface carries a permanent charge or compensating cations.

Montmorillonite and illite are 2:1 clays in which each layer consists of an octahedral sheet sandwiched between two tetrahedral sheets. 
Their external basal surfaces are both siloxane surfaces, but their layer charges differ in origin and magnitude.
The layer charge of montmorillonite arises from the substitution of \ce{Mg^{2+}} for \ce{Al^{3+}} in the octahedral sheet only ($-0.57$ e per unit cell) and is compensated on the external surfaces by sparse \ce{Na+} and \ce{Ca^{2+}}, with water in the interlayers. 
Both 2:1 models consisted of $7\times5\times3$ unit cells with a basal area of about 3.6 nm $\times4.5$ nm and were generated with ClayCode \cite{pollakModelingRealisticClay2024}. 

Unit-cell compositions, cation distributions and interlayer species are given in the Supplementary Information (SI), Table \siref{tab:clay}.
The two models are idealised end members, with no tetrahedral substitution in montmorillonite and mostly tetrahedral substitution in illite.

Representative molecules were selected from each of the four main fractions of crude oil, ten in total (Figure \ref{fig:model}\textit{b}): $n$-octane, $n$-dodecane, $n$-octadecane and $n$-eicosane (C8, C12, C18, C20) as saturates; benzene (BEN) and naphthalene (NAP) as aromatics; DMDA and SA as heteroatomic compounds; and, for asphaltenes, two structures built by Li and Greenfield on the basis of the Mullins model \cite{mullinsModifiedYenModel2010,derekd.liChemicalCompositionsImproved2014}, a polar asphaltene (ASPO) containing N and S heteroatoms and a non-polar asphaltene (ASNP) without heteroatoms. 
The clay layer was placed at the centre of the simulation box and molecules of a single component were packed above and below it, the number being calculated from the bulk density of the component and the pore volume (SI, Table \siref{tab:sys}).
Each system is therefore a pure-component phase, which isolates the interaction of one functional group with the surface. 
Polar compounds are normally dilute in an alkane matrix, so competition between components for the surface is not represented. 
Pure SA and NAP melt above 323 K (about 342 and 353 K), so these two components are simulated as liquids below their melting points; in an oil mixture they would be dissolved. 
The asphaltenes were constructed and added without additional pre-equilibration, and were left to equilibrate during the run.

The pores contain no water. 
The clay surfaces are dehydrated, and the only water in the models is the interlayer water of montmorillonite (488 \ce{H2O} molecules, SPC model), which does not contact the oil. 
This dehydrated condition isolates the intrinsic interactions of the surface sites with each component. 
Oil-wet clay surfaces in the subsurface may retain some water, for example hydration water of the exchangeable cations \cite{boekMonteCarloMolecular1995,fleuryCharacterizationQuantificationWater2013}, which can persist when an organic phase is in contact with the surface \cite{chenAdsorptionBehaviorBenzene2023,zhangDistributionMobilityCrude2019}; the dehydrated surface is therefore the limiting case in which an organic phase is in direct contact with the clay.

\subsection{Force fields and molecular dynamics simulations}
\label{sec:md}

The clays were described by the ClayFF force field \cite{cyganMolecularModelsHydroxide2004,cyganAdvancesClayffMolecular2021}, the interlayer water of montmorillonite by the SPC model \cite{berendsenInteractionModelsWater1981}, and the bonded and Lennard-Jones parameters of the oil molecules by CHARMM36 with CGenFF \cite{vanommeslaegheCHARMMGeneralForce2010}. 
To obtain partial charges closer to the quantum-mechanical charge distribution, we derived restrained electrostatic potential (RESP) charges for the oil molecules, following our earlier work on kaolinite pores and nanopore confinement \cite{zhaoRevealingCrucialEffects2024,zhaoMolecularDynamicsQuantitative2024}: each molecule was optimised at the B3LYP-D3(BJ)/def2-SVP level, the electrostatic potential was evaluated at the B3LYP-D3(BJ)/def2-TZVP level, both in implicit water (IEFPCM), on a Merz--Kollman grid with Gaussian 16 \cite{Gaussian16}, and charges were fitted to a single conformer in two stages with Multiwfn \cite{luMultiwfnMultifunctionalWavefunction2012,luComprehensiveElectronWavefunction2024}. 
RESP charges were used for all components on Kao and MMt except the two asphaltenes, which carry CGenFF charges in all systems, as a single-conformer RESP fit is less reliable for large, flexible molecules of 143 (ASPO) and 146 (ASNP) atoms.
In test simulations with CGenFF charges, C18 and C20 crystallised in the centre of the IMt pore within 50 ns at 323 K, above their melting points, whereas with RESP charges they remained liquid, as on Kao and MMt. 
The charge set of each system is listed in SI, Table \siref{tab:sys}, and the atomic charges are provided with the input files. 
Clay--oil cross interactions followed the Lorentz--Berthelot combining rules in all systems; this combination of ClayFF and CHARMM36 has been used previously for clay--hydrocarbon systems \cite{zhaoRevealingCrucialEffects2024,zhaoMolecularDynamicsQuantitative2024}, and related clay--organic models have been applied to crude-oil components on kaolinite surfaces, to realistic clay compositions and to shale-oil occurrence in clay-laminated shales \cite{tianUnderstandingModelCrude2018,pollakModelingRealisticClay2024,liuShaleOilOccurrence2026}.

Simulations were performed with GROMACS \cite{abrahamGROMACSHighPerformance2015}. 
Energy minimisation by steepest descent was followed by pre-equilibration in the isothermal--isobaric (NPT) ensemble and then production runs. 
Based on the temperature and pressure of shale oil reservoirs, the temperature was set to 323 K and the pressure normal to the basal surfaces to 10 MPa, with semi-isotropic pressure coupling so that the volume fluctuations in the $z$ direction and in the basal plane were independent \cite{zhaoRevealingCrucialEffects2024}. 
Electrostatic interactions were calculated with the particle mesh Ewald (PME) method, and the cut-off radius for the real-space electrostatic and van der Waals interactions was 1.2 nm. 
Temperature was controlled with the velocity-rescaling thermostat (coupling constant 0.2 ps) and pressure with the Berendsen, Parrinello--Rahman or stochastic cell-rescaling barostat, depending on the system (coupling constant 1--5 ps, compressibility $4.5\times10^{-5}$ bar$^{-1}$). 
Bonds involving hydrogen atoms were constrained with the LINCS algorithm. 
The time step was 1 fs for all systems, and production runs lasted 20--50 ns. 
Equilibration was assessed from the evolution of the density profiles with the DynDen software \cite{degiacomiDynDenAssessingConvergence2021} (SI, Section \siref{si:equil} and Figure \siref{fig:dynden}).
Therefore, analyses used the last 5 ns of the production run, or the last 2.5 ns for the seven Kao systems.
The number of molecules and the pore width of each system are listed in the SI, Table \siref{tab:sys}.
Renderings of final frame of representative systems are given in the SI, Figure \siref{fig:final}.


\subsection{Analysis of simulation results}
\label{sec:analysis}

\subsubsection{Adsorption layers and adsorption amount}
\label{sec:adsorption}

The oil density near clay basal surfaces shows a multilayer oscillatory distribution. 
Adsorption layers were identified from the number density profile of oil atoms normal to the basal surface following our previous work \cite{zhaoRevealingCrucialEffects2024, zhaoMolecularDynamicsQuantitative2024}: layers whose peak density exceeded the bulk density by more than 2\% in at least four of five time blocks, counted outwards from the first layer, were provisionally identified as adsorption layers, and the final number of layers was set by whether each layer was laterally continuous in the two-dimensional number density distribution (SI, Section \siref{si:layers} and Figure \siref{fig:profiles}).

The adsorption-layer thickness $h$ on each side is the distance from the onset of the oil density to the outer boundary of the outermost adsorption layer, and the total thickness on both walls, measured from the basal O planes, is $H$. Oil molecules within the adsorption layers were counted as adsorbed. 
The adsorption amount per unit area $C_\mathrm{a}$ is
\begin{equation}
  C_\mathrm{a}=\frac{m_\mathrm{a}}{A_\mathrm{m}}=\frac{10^3 N_\mathrm{ad}\,M}{N_\mathrm{A}\,A_\mathrm{m}},
  \label{eq:ca}
\end{equation}

\noindent where $m_\mathrm{a}$ is the mass of oil molecules in the adsorption layers on one side, in mg; $N_\mathrm{ad}$ is the number of molecules in the adsorption layers on that side; $M$ is the molar mass, in g\,mol$^{-1}$; $N_\mathrm{A}$ is the Avogadro constant; $A_\mathrm{m}$ is the accessible surface area of the basal surface on that side, in m$^2$, which removes the geometric difference caused by the different atomic corrugation of the surfaces (SI, Section \siref{si:layers}); and $C_\mathrm{a}$ is in mg\,m$^{-2}$.

The total thickness $H$ of the adsorption layers on both walls is the sum of $h$ on both sides and the distances from the density onsets to the O planes (0.10--0.18 nm). 
It equals the width of a slit pore that is entirely occupied by the adsorbed phase, and is reported as the pore-scale measure of the adsorbed region (Table \ref{tab:params}). 
These can be extrapolated to other pore sizes and geometries \cite{zhaoMolecularDynamicsQuantitative2024}, as discussed in the SI, Section \siref{si:geometry} and Table \siref{tab:geometry}.

\subsubsection{First-adsorption-layer structure and interaction energy}
\label{sec:l1energy}

The first adsorption layer is in direct contact with the basal surface, and its molecular orientation and anchoring reflect how a component interacts with the surface. 
Orientation was expressed as the tilt angle $\alpha$ between the molecular axis (chain molecules) or the ring plane (aromatic and fused rings) and the basal plane, so that $\alpha = 0^\circ$ denotes a molecule lying flat and $\alpha = 90^\circ$ an upright chain or an edge-on ring, as in our analysis of $n$-octane in kaolinite slit pores \cite{zeng2025quantitative, goldie2022identification}. 
For DMDA and SA, the elevation angle $\beta$ of the head-to-tail vector is positive, $\beta > 0$, when the tail points into the oil phase.
The first-layer area per molecule $A_\mathrm{L1}$ is the projected area of the basal surface divided by the number of first-layer molecules. 
Heteroatomic molecules were counted as anchored if the head group accepted a hydrogen bond from a hydroxyl of the Kao HYO surface, coordinated to an external cation, or, for SA, donated a hydrogen bond from the carboxyl hydroxyl to a basal O atom; the geometric criteria are given in the SI, Section \siref{si:l1}, Table \siref{tab:anchor} and Figure \siref{fig:criteria}.

Oil--clay interaction energies were recalculated from 51 frames sampled uniformly within the analysis window, divided into van der Waals (LJ) and Coulomb contributions, and normalised by the projected area of the basal surface (kJ\,mol$^{-1}$\,nm$^{-2}$). 
For kaolinite, the HYO and SIO surfaces were treated separately by using the oil molecules in the corresponding half of the pore (SI, Section \siref{si:energy}).  
These are potential energies and do not include entropy.

\subsubsection{Lateral diffusion coefficients}
\label{sec:diffusion}

Lateral diffusion coefficients parallel to the basal surface were obtained from the two-dimensional Einstein relation for molecules in slices at different distances from the basal O plane, after subtracting the collective lateral sliding of the molecules in each slice (SI, Section \siref{si:diffusion}). 
The ratio of the near-wall to the pore-centre coefficient, $D_\mathrm{w}/D_\mathrm{c}$, indicates how strongly motion is reduced near the wall. 
Over the fit window, the exponent $\gamma$ of the mean square displacement ($\mathrm{MSD} \propto t^{\gamma}$) of near-wall molecules on MMt and IMt is 0.91--0.97 for BEN but 0.52--0.53 for DMDA and 0.30--0.32 for SA, and SA remains sub-diffusive at the pore centre ($\gamma$ = 0.49--0.60); the coefficients of DMDA and SA are therefore effective values. 
A model-free comparison, the ratio of the near-wall to the pore-centre mean square displacement at 100 ps, gives the same clay order as $ D_\mathrm{w}/D_\mathrm{c} $ (DMDA: 0.52--0.61 on Kao against 0.14--0.19 on the 2:1 clays; SA: 0.43--0.53 against 0.26).


\section{Results and discussion}
\label{sec:results}


\subsection{The clay order of adsorption amount depends on the component class and follows the extent of layering}
\label{sec:ads}

This section compares the density distributions, adsorption amounts and adsorption-layer thicknesses of the 30 systems and establishes the clay order of adsorption for each class of components.

\begin{figure}[H]
\centering\includegraphics[width=0.8\textwidth]{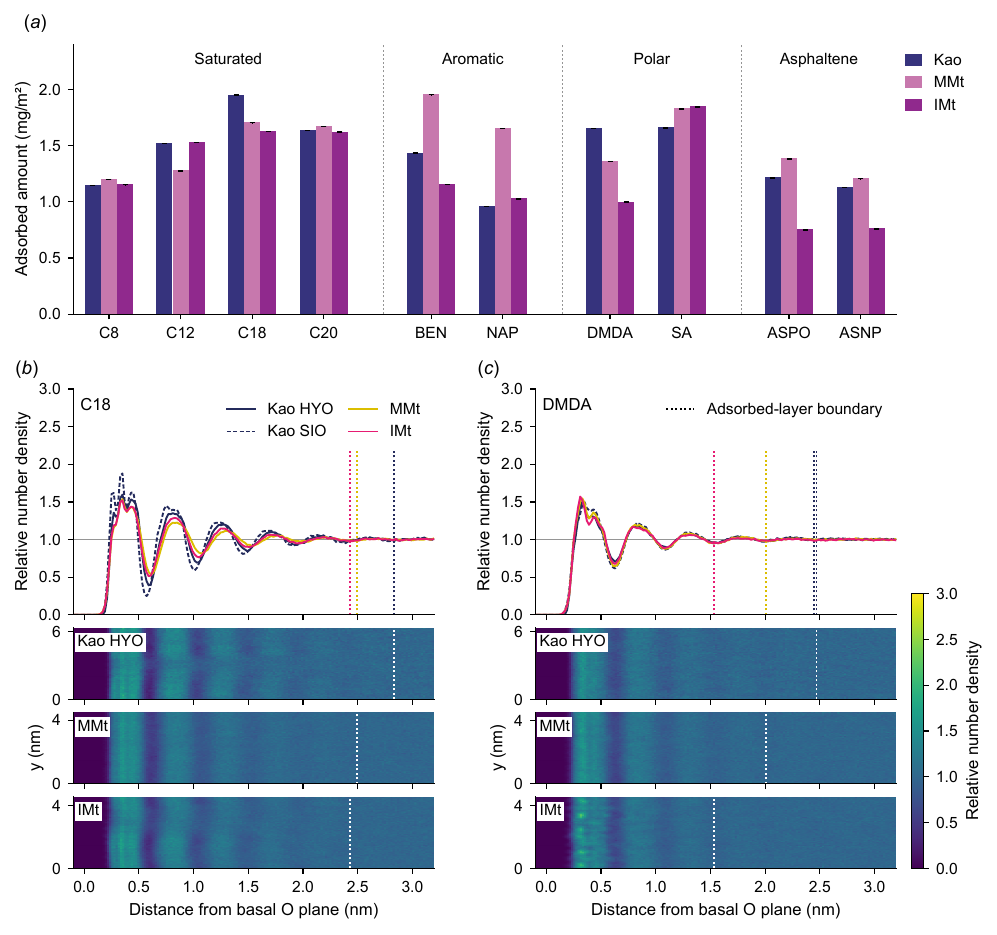}
\caption{Adsorption amount and adsorption-layer structure of the ten oil components on the three clays. (\textit{a}) Adsorption amount per unit area $C_\mathrm{a}$ normalized by the accessible surface area; error bars are standard errors of five block averages over the analysis window. (\textit{b}) C18 and (\textit{c}) DMDA: relative number density distributions (top) and two-dimensional number density distributions of the adsorption layers (bottom), plotted against the distance from the basal O plane; dotted lines mark the outer boundaries of the adsorption layers. Density distributions of the other eight components are given in the SI, Figure \siref{fig:profiles}.}
\label{fig:ads}
\end{figure}

Figure \ref{fig:ads}\textit{b,c} shows the relative number density distributions of C18 and DMDA near the basal surfaces of the three clays. 
Both components show multilayer oscillatory distributions near all surfaces, with amplitudes decaying layer by layer into the pore and returning to the bulk density about 1.5--2.8 nm from the wall, consistent with previous simulations of clay slit pores \cite{zhaoRevealingCrucialEffects2024,zhaoMolecularDynamicsQuantitative2024}. 
The two-dimensional distributions show that each adsorption layer is laterally continuous along the surface, with adjacent layers separated by low-density bands. 
The clays differ mainly not in the first layers but in how far the layering extends into the pore. 
The outer boundary of the C18 adsorption layers lies 0.3--0.4 nm farther from the wall on Kao than on MMt and IMt.
The difference is larger for DMDA: the first two peaks almost coincide on the three clays, yet the outer boundary, measured from the basal octahedral plane, shortens from 2.46 nm on Kao to 1.54 nm on IMt, where the oscillations beyond the third layer cannot be distinguished from the bulk phase. 
In the first DMDA layer on IMt, equally spaced high-density spots indicate molecules fixed at specific surface sites (Section \ref{sec:binding}(\ref{sec:sites})).

Following the method in Section \ref{sec:analysis}(\ref{sec:adsorption}), the adsorption amount per unit area $C_\mathrm{a}$ was calculated from equation \eqref{eq:ca} (Figure \ref{fig:ads}\textit{a}, Table \ref{tab:params}). 
Across the 30 systems $C_\mathrm{a}$ ranges from 0.75 to 2.00 mg\,m$^{-2}$, and the effect of the clay differs among component classes. 
Saturates are the least sensitive to clay type, with differences of no more than 23\% for the same component on the three clays. 
On the same clay, $C_\mathrm{a}$ increases with carbon number from C8 to C18, as in our earlier kaolinite simulations \cite{zhaoRevealingCrucialEffects2024}, but this increase follows the molar mass: expressed in molecules per nm$^{2}$, the adsorbed amount decreases from about 6 for C8 to about 3.5 for C20 on all three clays (SI, Table \siref{tab:perarea}). 
Aromatics, heteroatomic compounds and asphaltenes are sensitive to clay type, with different clay orders. 
Aromatics and asphaltenes are adsorbed most on MMt; for example, $C_\mathrm{a}$ of BEN on MMt is about 1.7 times that on IMt, and both asphaltenes follow the order MMt $>$ Kao $>$ IMt. 
The two heteroatomic compounds show different clay orders: DMDA follows Kao $>$ MMt $>$ IMt, with a 1.7-fold difference between the extremes, whereas SA is adsorbed least on the Kao HYO surface (1.43 mg\,m$^{-2}$) and to a similar extent on the Kao SIO surface and the two 2:1 clays (1.83--1.88 mg\,m$^{-2}$). 
The adsorption amount is an absolute amount within the layered region and not a surface excess, so the values are used to compare systems with one another and give an indication, but are not compared directly with experimental adsorption data.

The clay order of the adsorption amount corresponds to the order of the adsorption-layer thickness. Except for C20, which is almost identical on the three clays, the clay order of $C_\mathrm{a}$ for the other nine components matches the order of the thickness per side $h$ (Table \ref{tab:params}); 
for example, $h$ of DMDA decreases from 2.29 nm on Kao to 1.39 nm on IMt. 
By contrast, the amount immediately adjacent to the basal surface differs little among the clays. 
When the number density is integrated within 1.0 nm of the O plane (about two molecular layers) and normalised by the accessible surface area ($C_{1.0}$, Table \ref{tab:params}), the ten components differ by no more than 12\% among the four basal surfaces, whereas $C_\mathrm{a}$ of DMDA differs 1.7-fold between the extremes and the amount within 1.0 nm differs by less than 6\%. 
Since $C_\mathrm{a}$ is the integral of the oil density over the adsorbed region, a larger $C_\mathrm{a}$ on one clay follows directly from a thicker layered region once the first two layers are similar. 
The finding is therefore that all three clays pack the first one or two layers of oil similarly, and that they differ in how far ordered layering extends into the pore. 

At the pore scale, the differences in adsorption amount among the clays appear as differences in the total adsorption-layer thickness $H$ (Table \ref{tab:params}). 
$H$ ranges from 2.0 nm for the asphaltenes on IMt to 5.7 nm for C18 on Kao, and for DMDA it decreases from 4.9 nm on Kao to 3.1 nm on IMt, so that the clay order of $H$ is the same as that of $h$ and $C_\mathrm{a}$. 
A slit pore of width $H$ would be entirely occupied by the adsorbed phase, and the values lie in the range of mesopore widths of clay-rich shales.

This shows that there is no single clay order of adsorption capacity that applies to all components. 
Previous comparisons of the three clays have mostly given an overall order from the adsorption of a few molecules, for example that montmorillonite adsorbs more strongly than illite and kaolinite \cite{caoNanoscaleLiquidHydrocarbon2020}, whereas vapour adsorption experiments found that the order of several hydrocarbons on different clays can be reversed \cite{zhangAdsorptionPropertiesHydrocarbons2017}. 
Here MMt shows the highest adsorption of aromatics and asphaltenes, consistent with the former conclusion, but the three clays differ little for saturates, Kao is highest for DMDA, and the 2:1 clays exceed Kao for SA.
Saturates interact with the three basal surfaces mainly through dispersion and have a similar extent of layering, whereas aromatics, heteroatomic compounds and asphaltenes can also interact specifically with surface hydroxyls or compensating cations, so their extent of layering differs among the clays and their adsorption order varies with the component. 
We next examine how these specific interactions appear in the orientation and anchoring of near-wall molecules.

\begin{table}[H]
\caption{Adsorption parameters of the 30 systems. $h$, adsorption-layer thickness per side, measured from the onset of the oil density; $H$, total adsorption-layer thickness on both walls, measured from the basal O planes; $C_\mathrm{a}$, adsorption amount per unit area; $C_{1.0}$, adsorption amount within 1.0 nm of the basal O plane; $A_\mathrm{L1}$, first-layer area per molecule; $D_\mathrm{w}/D_\mathrm{c}$, near-wall to pore-centre diffusion ratio (indicative). 
Paired values are for the HYO/SIO surfaces of Kao or the two surfaces of MMt and IMt; $H$ is the sum over both walls and is therefore a single value; --, not determined.}
\label{tab:params}
\centering\footnotesize\setlength{\tabcolsep}{4pt}
\begin{tabular}{llcccccc}
\hline
 & & $h$ (nm) & $H$ (nm) & $C_\mathrm{a}$ (mg\,m$^{-2}$) & $C_{1.0}$ (mg\,m$^{-2}$) & $A_\mathrm{L1}$ (nm$^2$) & $D_\mathrm{w}/D_\mathrm{c}$ \\
\hline
C8 & Kao & 1.77 / 1.81 & 3.9 & 1.134 / 1.161 & 0.526 / 0.556 & 0.67 / 0.66 & 0.81 / 0.57 \\
 & MMt & 1.83 & 4.0 & 1.201 & 0.558 & 0.63 & 0.56 \\
 & IMt & 1.79 & 3.9 & 1.153 & 0.548 & 0.68 & -- \\
C12 & Kao & 2.21 / 2.21 & 4.8 & 1.493 / 1.548 & 0.562 / 0.594 & 0.92 / 0.90 & 0.80 / 0.53 \\
 & MMt & 1.81 & 3.9 & 1.275 & 0.599 & 0.89 & 0.48 \\
 & IMt & 2.21 & 4.7 & 1.530 & 0.597 & 0.89 & -- \\
C18 & Kao & 2.67 / 2.63 & 5.7 & 1.896 / 2.002 & 0.616 / 0.667 & 1.22 / 1.20 & 0.66 / 0.30 \\
 & MMt & 2.33 & 5.0 & 1.704 & 0.624 & 1.24 & 0.62 \\
 & IMt & 2.27 & 4.9 & 1.628 & 0.613 & 1.33 & 0.58 \\
C20 & Kao & 2.21 / 2.15 & 4.7 & 1.585 / 1.687 & 0.624 / 0.677 & 1.38 / 1.27 & 0.70 / 0.25 \\
 & MMt & 2.25 & 4.8 & 1.672 & 0.638 & 1.35 & 0.54 \\
 & IMt & 2.19 & 4.7 & 1.621 & 0.645 & 1.31 & 0.45 \\
\hline
BEN & Kao & 1.73 / 1.95 & 4.0 & 1.426 / 1.441 & 0.643 / 0.662 & 0.35 / 0.33 & 0.75 / 0.77 \\
 & MMt & 2.39 & 5.0 & 1.952 & 0.719 & 0.28 & 0.17 \\
 & IMt & 1.51 & 3.2 & 1.153 & 0.675 & 0.30 & 0.16 \\
NAP & Kao & 1.01 / 1.09 & 2.4 & 0.957 / 0.961 & 0.748 / 0.762 & 0.47 / 0.46 & 0.66 / 1.06 \\
 & MMt & 1.75 & 3.8 & 1.655 & 0.795 & 0.40 & 0.24 \\
 & IMt & 1.15 & 2.6 & 1.026 & 0.754 & 0.42 & -- \\
\hline
DMDA & Kao & 2.29 / 2.29 & 4.9 & 1.629 / 1.682 & 0.596 / 0.625 & 1.33 / 1.03 & 0.58 / 0.50 \\
 & MMt & 1.85 & 4.0 & 1.362 & 0.628 & 1.22 & 0.15 \\
 & IMt & 1.39 & 3.1 & 0.998 & 0.614 & 1.37 & 0.11 \\
SA & Kao & 1.85 / 2.27 & 4.4 & 1.432 / 1.884 & 0.673 / 0.719 & 1.56 / 1.18 & 0.34 / 0.43 \\
 & MMt & 2.23 & 4.7 & 1.827 & 0.705 & 1.55 & 0.16 \\
 & IMt & 2.31 & 4.8 & 1.845 & 0.694 & 1.72 / 2.12 & 0.18 \\
\hline
ASPO & Kao & 1.31 / 1.29 & 2.9 & 1.205 / 1.221 & 0.767 / 0.802 & 3.71 / 4.90 & -- \\
 & MMt & 1.41 & 3.1 & 1.381 & 0.812 & 5.30 / 3.50 & -- \\
 & IMt & 0.85 & 2.0 & 0.750 & 0.759 & 5.44 / 3.31 & -- \\
ASNP & Kao & 1.25 / 1.19 & 2.8 & 1.130 / 1.126 & 0.748 / 0.775 & 4.73 / 4.85 & -- \\
 & MMt & 1.29 & 2.9 & 1.206 & 0.783 & 4.64 & -- \\
 & IMt & 0.85 & 2.0 & 0.759 & 0.763 & 5.35 / 3.31 & -- \\
\hline
\end{tabular}
\end{table}


\subsection{Surface sites set the binding mode}
\label{sec:binding}

This section analyses the orientation and anchoring of the first adsorption layer, the adsorption sites on the basal surfaces and the resulting interaction energies.

\subsubsection{Polar head groups are anchored by hydroxyls on kaolinite and by external cations on the 2:1 clays}
\label{sec:orient}

Figure \siref{fig:orient_si} in the electronic supplementary material shows the orientation of near-wall molecules of four representative components as a function of height above the basal surface, defined in Section \ref{sec:analysis}(\ref{sec:l1energy}). 
The distributions of C12 are almost identical on the four basal surfaces: in the contact layer the angle between the chain axis and the basal surface is mostly within $15^\circ$, so the molecules lie flat, the second layer remains predominantly flat, and the orientation becomes progressively random farther out, as found for $n$-octane in kaolinite slit pores \cite{zeng2025quantitative}. 
The area per C12 molecule differs by less than 4\% among the four basal surfaces (Table \ref{tab:params}). 
The contact layer of BEN (molecular centres within 0.40 nm of the O plane) is likewise predominantly flat, with 58--73\% of the molecules having ring planes inclined by less than $30^\circ$ to the basal surface, far more than the 13\% expected for random orientation. 
The only difference among the clays is that the contact layers on MMt and IMt also contain a fraction of edge-on molecules, which is almost absent on Kao. 
Non-polar components therefore adhere flat to the basal surfaces of all three clays, consistent with the similar near-wall adsorption amounts in Section \ref{sec:ads}.

\begin{figure}[H]
\centering\includegraphics[width=0.8\textwidth]{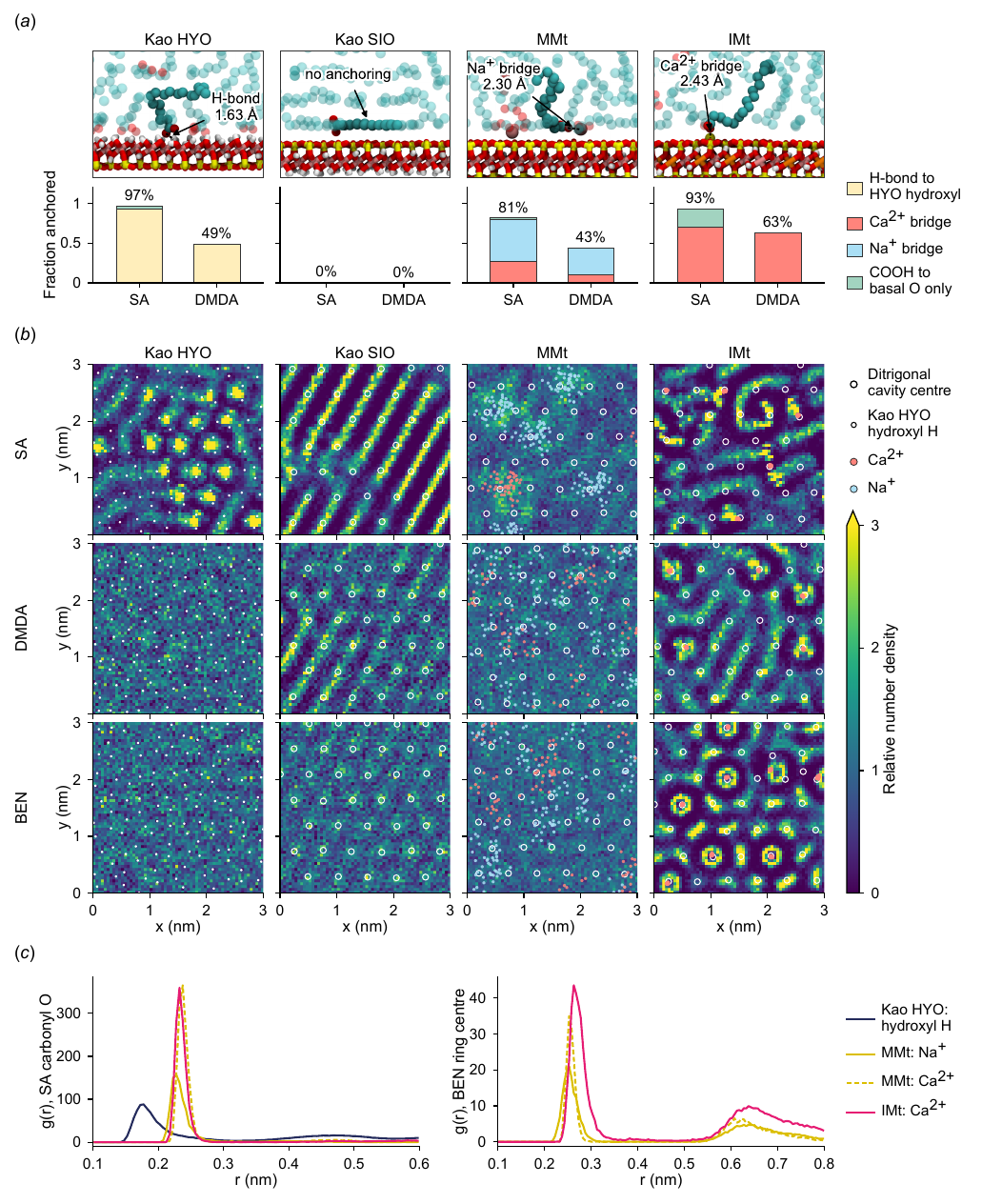}
\caption{Anchoring of polar head groups and adsorption sites in the first adsorption layer.
(\textit{a}) Local configurations of SA on the four basal surfaces (with anchoring contact distances) and anchored fractions of first-layer SA and DMDA molecules, coloured by anchoring mode; the two surfaces of MMt and IMt are pooled. 
(\textit{b}) Two-dimensional number density distributions of the first layers of SA, DMDA and BEN on the four basal surfaces ($3\times3$ nm$^2$ windows; upper basal surface for MMt and IMt), normalised by the mean over the whole basal surface (values above 3 are shown in the top colour), with the same height cut-off above the basal surface for each component; overlaid are hydroxyl H on the Kao HYO surface (white dots), centres of the ditrigonal cavities of the siloxane surface (white circles) and positions of the external \ce{Ca^{2+}} and \ce{Na+}. 
Cation positions are superimposed from frames every 0.1 ns over the analysis window: the cations on MMt migrate across the basal surface, so the points from different frames spread into clouds, whereas the \ce{Ca^{2+}} on IMt show little displacement, so the points from different frames coincide. Maps for C12 and ASPO are given in the SI, Figure \siref{fig:sites_si}. 
(\textit{c}) Radial distribution functions between the SA carbonyl O and the hydroxyl H of the Kao HYO surface or the external cations (left), and between the benzene ring centre and the external cations (right); line colours denote the surface, and the dashed line denotes \ce{Ca^{2+}} on MMt.}
\label{fig:anchsites}
\end{figure}

In contrast to the non-polar components, DMDA and SA show upward-tilted molecules on Kao HYO, MMt and IMt: outside the contact layer there is a distribution region with elevation angles of $30^\circ$--$90^\circ$ (SI, Figure \siref{fig:orient_si}), in which the polar head groups lie on the basal surface and the tails extend obliquely into the oil phase, while the remaining molecules in the contact layer are still predominantly flat. 
This region is absent on the Kao SIO surface, where both components form only flat-lying layers, as the alkanes do. 
The upward-tilted configuration corresponds to anchoring of the head group. According to the criteria in Section \ref{sec:analysis}(\ref{sec:l1energy}) (Figure \ref{fig:anchsites}\textit{a}), 97\% of the first-layer SA molecules are anchored on the Kao HYO surface, 78--85\% on MMt and 90--96\% on IMt (ranges over the two surfaces of each 2:1 clay); the anchored fraction of DMDA is lower than that of SA (49\% on Kao HYO, 39--48\% on MMt and 58--68\% on IMt), and on the Kao SIO surface almost no molecules of either component are anchored. 
The tails of anchored molecules are tilted upward to a similar extent on the three clays, and what differs is the binding site used by the head group. 
On the Kao HYO surface almost all anchoring occurs through hydrogen bonds donated by surface hydroxyls to the carbonyl O or the amine N; on MMt, \ce{Na+} bridges dominate; on IMt, \ce{Ca^{2+}} bridges dominate, with all DMDA bridged by \ce{Ca^{2+}} and about one quarter of SA hydrogen-bonded to basal O only through the carboxyl hydroxyl. 
All three clays can therefore anchor polar head groups and tilt the tails upward, but through different sites.

The difference in anchoring sites originates from the surface chemistry of the three basal surfaces. 
The Kao HYO surface is densely covered with outer-surface hydroxyls (12.8 nm$^{-2}$, Figure \ref{fig:model}\textit{a}), which donate hydrogen bonds to the carbonyl O and the amine N. 
The Kao SIO surface has neither hydroxyl donors nor compensating cations, so only dispersion acts between the head groups and the surface, and SA and DMDA lie flat like the alkanes; the two SA configurations on the two kaolinite surfaces agree with the simulations of Tian \textit{et al.} \cite{tianUnderstandingModelCrude2018}. 
The external basal surfaces of MMt and IMt are both siloxane surfaces without hydroxyl donors, so the polar head groups coordinate with the external compensating cations, whose type and number determine the bridging mode: the external cations of MMt are sparse and mainly \ce{Na+}, whereas the external surfaces of IMt are densely covered with \ce{Ca^{2+}}, which accounts for the highest anchored fraction of DMDA on IMt. 
Studies on mica surfaces have also observed that \ce{Ca^{2+}} promotes carboxylic acid adsorption: in the aqueous phase, \ce{Ca^{2+}} fixes carboxylate through cation bridges more strongly than \ce{Na+} \cite{kobayashiStabilityEvaluationCation2017}, whereas in the dehydrated oil phase studied here the protonated carboxyl group coordinates directly with the external cations. 
Anchoring changes how, and how firmly, the first-layer molecules bind to the basal surface, whereas the amount of oil accommodated in the first layer is similar on the three clays (Section \ref{sec:ads}).

\subsubsection{External cations are localised in the ditrigonal cavities of illite but migrate across montmorillonite}
\label{sec:sites}

The location of the binding sites on the surface, and their effect on the in-plane arrangement of near-wall molecules, are shown by the two-dimensional number density distributions of the first layer (Figure \ref{fig:anchsites}\textit{b}; SI, Section \siref{si:l1} and Figure \siref{fig:sites_si}).  
Taking SA as an example, the in-plane arrangement of the first layer differs among the four basal surfaces. 
On the Kao HYO surface, SA forms regularly arranged high-density spots at fixed positions, and the radial distribution function between the carbonyl O and the hydroxyl H shows a sharp peak at 0.18 nm (Figure \ref{fig:anchsites}\textit{c}), indicating that the head groups are fixed to the hydroxylated surface by hydrogen bonds. 
On the Kao SIO surface, which offers no anchoring sites, the flat-lying SA molecules align parallel to one another in regular stripes. On MMt the SA distribution is nearly uniform without a fixed pattern, whereas on IMt curved stripes and high-density spots appear with \ce{Ca^{2+}} as nodes. 
On both 2:1 clays the radial distribution functions between the carbonyl O and the cations peak at 0.23--0.24 nm, so the coordination distance is the same and the different in-plane patterns arise from the positions of the cations on the basal surface.

The \ce{Ca^{2+}} ions on the external surfaces of IMt are localised at the centres of the ditrigonal cavities, with a median distance to the nearest cavity centre of only 0.04 nm, whereas \ce{Na+} and \ce{Ca^{2+}} on the external surfaces of MMt show no positional preference for the cavities, with a median distance of 0.19 nm for both, equal to the value expected for random in-plane positions. 
The cations on MMt also migrate widely across the basal surface, with maximum displacements of individual ions of about 1 nm within the 5 ns analysis window, whereas the \ce{Ca^{2+}} on IMt show little displacement. 
This is the origin of the ion clouds on MMt in Figure \ref{fig:anchsites}\textit{b}; although each IMt surface carries more \ce{Ca^{2+}}, their positions in different frames coincide in single points. 
The immobile \ce{Ca^{2+}} ions therefore act as fixed adsorption sites for near-wall molecules on IMt. 
The high-density spots in the first DMDA layer coincide with the \ce{Ca^{2+}} positions, and are the equally spaced spots on IMt in Figure \ref{fig:ads}\textit{c}. 
BEN carries no heteroatom, yet it is also distributed in rings centred on the cavities occupied by \ce{Ca^{2+}}, and the radial distribution function between the benzene ring centre and \ce{Ca^{2+}} peaks at 0.26 nm (Figure \ref{fig:anchsites}\textit{c}), indicating direct contact between the aromatic ring and \ce{Ca^{2+}} and the formation of cation--$\pi$ interactions \cite{maCationPiInteraction1997,zhuCationPiBonding2004}. 
On MMt, where the cation positions are not fixed, the first-layer distributions of DMDA and BEN are nearly uniform. 
In the dehydrated models the external cations carry no hydration shell, which favours direct contact with the organic molecules.

Whether cations are fixed on the basal surface is consistent with the location and magnitude of the layer charge. 
The layer charge of IMt arises mostly from tetrahedral substitution (Section \ref{sec:model}), so the negative charge lies close to the O atoms of the external basal surface and \ce{Ca^{2+}} is drawn to the cavity centres. 
The layer charge of MMt arises from octahedral substitution, farther from the external surface, so the surface binds the cations more weakly, and the few \ce{Ca^{2+}} on MMt migrate across the surface in the same way as \ce{Na+}. 
This agrees with the understanding of hydrated smectites, in which tetrahedral charge sites lie closer to the cations and octahedral sites deeper within the layer, so that the cations form different surface complexes \cite{spositoSurfaceGeochemistryClay1999}. 
Two further differences between the models contribute. 
\ce{Ca^{2+}} is divalent and is bound more tightly than monovalent \ce{Na+}, and the external charge density of IMt (1.5--1.9 e\,nm$^{-2}$) is about three times that of MMt (0.49--0.73 e\,nm$^{-2}$), following from its higher overall layer charge. 
The models are idealised end members, with no tetrahedral substitution in MMt and mostly tetrahedral substitution in IMt, so separating the effect of charge location from those of cation valence and charge density would require additional models. 
Chen and Hu, using grand canonical Monte Carlo simulations of gas-phase benzene adsorption on clays, likewise found that the surface cations of montmorillonite and mica are important adsorption sites for benzene \cite{chenAdsorptionBehaviorBenzene2023}; in that study the cations on both 2:1 minerals were \ce{K+}. 
Overall, whether the cations are fixed on the basal surface determines whether near-wall molecules are arranged around fixed sites or distributed uniformly.

The polar asphaltene ASPO binds in the same ways as SA: on the Kao HYO surface about half of the first-layer molecules form hydrogen bonds with surface hydroxyls through N or S, on the Kao SIO surface there is no anchoring, and on MMt and IMt the molecules are bridged by cations, most of them to \ce{Ca^{2+}} on IMt. 
The pyridinic N lies within the fused-ring core and the S in a ring attached to the core, so the core remains flat on the basal surface when the heteroatoms bind, and the in-plane pattern of the first ASPO layer is set by the molecular shape (SI, Figure \siref{fig:sites_si}). 
The basal surfaces therefore offer three types of binding site: hydroxyls on the Kao HYO surface anchor polar head groups through hydrogen bonds; external compensating cations bind polar molecules and aromatics through cation bridges and cation--$\pi$ interactions, acting as fixed sites when localised in the cavities on IMt but being sparse and mobile on MMt; and the Kao SIO surface has no specific sites, so near-wall molecules lie flat and their in-plane arrangement is set by intermolecular packing.


\subsubsection{Coulomb interactions with polar sites distinguish the clays, whereas dispersion does not}
\label{sec:energy}

\begin{figure}[H]
\centering\includegraphics[width=0.8\textwidth]{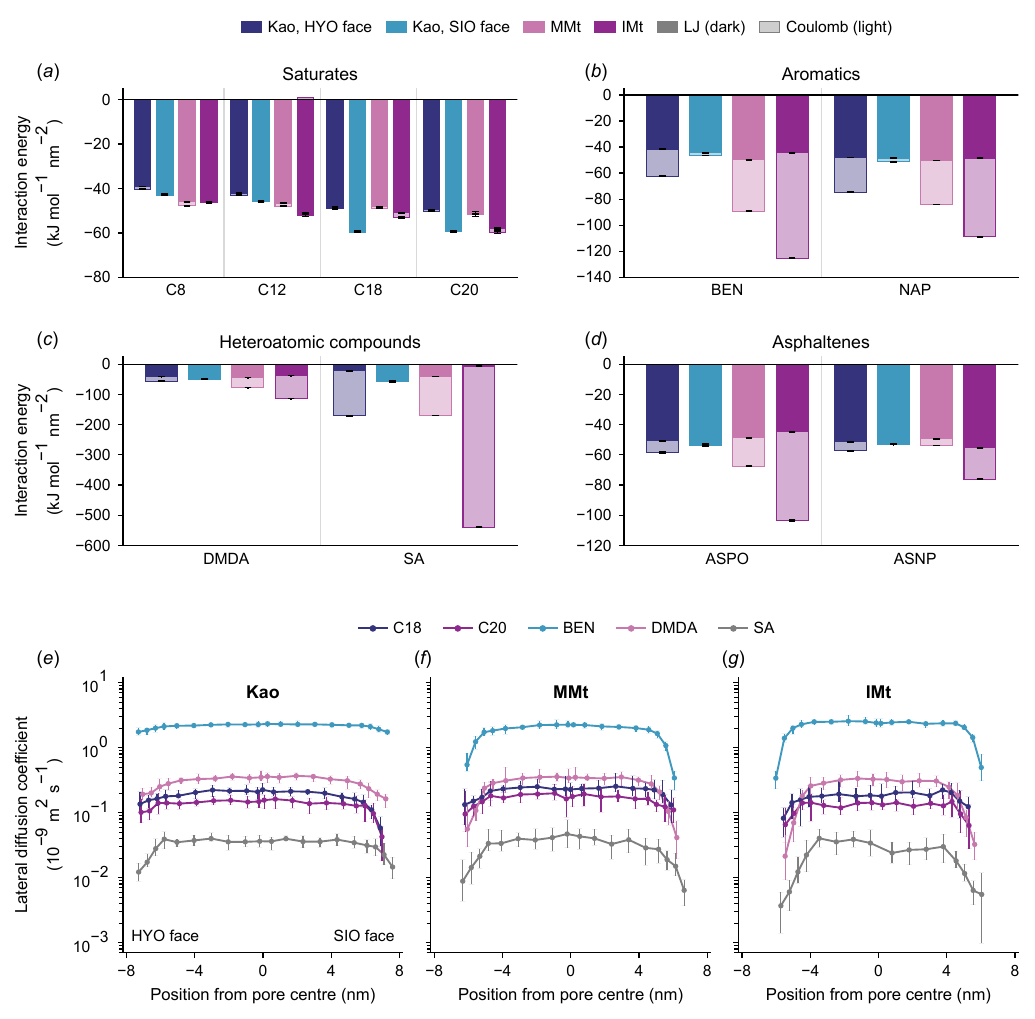}
\caption{Interaction energies between oil and the four basal surfaces (normalised by the projected area of the basal surface) and near-wall mobility. (\textit{a}) Saturates; (\textit{b}) aromatics; (\textit{c}) heteroatomic compounds; (\textit{d}) asphaltenes. Each bar is divided into LJ (dark) and Coulomb (light) contributions; for Kao, values for the HYO and SIO surfaces are obtained from the oil molecules in the corresponding half of the pore, and values for MMt and IMt are averages over the two surfaces. Error bars are standard errors of five block averages over the analysis window (at most 1.4 kJ\,mol$^{-1}$\,nm$^{-2}$, mostly smaller than the caps). The vertical axis ranges differ among panels. (\textit{e--g}) Lateral diffusion coefficients of C18, C20, BEN, DMDA and SA as functions of position relative to the pore centre on Kao (\textit{e}), MMt (\textit{f}) and IMt (\textit{g}); in Kao pores the left wall is the HYO surface and the right wall is the SIO surface. Symbols are values fitted over the whole analysis window, and error bars show the range of results from 10 time blocks; symbols at the same position are offset horizontally by up to 0.16 nm for clarity.}
\label{fig:enmob}
\end{figure}

The three clay basal surfaces bind near-wall oil molecules in different ways, and in the interaction energies this appears as a difference in the Coulomb contribution, whereas the dispersion contribution differs little among the four basal surfaces (Figure \ref{fig:enmob}\textit{a--d}). 
The calculation is described in Section \ref{sec:analysis}(\ref{sec:l1energy}). 
Because the near-wall adsorption amount within 1.0 nm of the basal surface differs by no more than 12\% among the surfaces (Section \ref{sec:ads}), differences in the interaction energy per unit area reflect how strongly near-wall molecules bind to the surface and not how many there are. 
For all components except SA, the LJ contributions on the four basal surfaces lie between about $-40$ and $-60$ kJ\,mol$^{-1}$\,nm$^{-2}$; on the three surfaces that carry polar sites (Kao HYO, MMt and IMt), the interaction energy of SA is dominated by the Coulomb contribution.
For SA, the LJ term is small (about $-5$ kJ\,mol$^{-1}$\,nm$^{-2}$ on IMt) because close contacts with cations and hydroxyls add short-range repulsion.
The Coulomb term of saturates is less than 4\% of their interaction energy, consistent with their flat-lying configurations stabilised by dispersion on all four basal surfaces (Section \ref{sec:binding}(\ref{sec:orient})).

The magnitude of the Coulomb interaction depends on the polar sites offered by the basal surface (Figure \ref{fig:enmob}\textit{b--d}). 
The Kao SIO surface carries neither hydroxyls nor cations, so the Coulomb terms of all components on it are close to zero and the interaction energy consists of dispersion alone. 
The hydroxyls of the Kao HYO surface give marked Coulomb interactions with aromatics, DMDA and SA: the Coulomb term accounts for about one third of the interaction energy of the aromatics, and for nearly 90\% of that of SA, whose carbonyl O forms hydrogen bonds with the hydroxyls. 
On the two 2:1 clays the Coulomb terms of aromatics, DMDA, SA and ASPO are all largest on IMt. 
For aromatics, DMDA and ASPO they decrease in the order IMt, MMt, Kao HYO, Kao SIO, and are about 2--3 times larger on IMt than on MMt; the interaction energy of SA on IMt reaches $-539$ kJ\,mol$^{-1}$\,nm$^{-2}$, about three times that on Kao HYO. 
When the real-space part of the Coulomb interaction is split into oil--clay-layer and oil--external-cation contributions  (SI, Table \siref{tab:coul_split}), the external-cation contribution dominates for SA and DMDA on both 2:1 clays and for aromatics and ASPO on IMt, corresponding to the cation bridges (Section \ref{sec:binding}(\ref{sec:orient})) and cation--$\pi$ interactions (Section \ref{sec:binding}(\ref{sec:sites})).

The strength of these sites is consistent with their charge density. 
The external charge density of IMt is about three times that of MMt (Section \ref{sec:binding}(\ref{sec:sites})), and polar molecules and aromatics also have the largest Coulomb interactions on IMt.
The interaction energies of SA on Kao HYO and MMt are of the same order, so the hydroxyls of the Kao HYO surface and the external cations of MMt bind SA with comparable strength per unit area. 
Experimental measurements on kaolinite give the same order of components: atomic force microscopy shows that the adhesion of kaolinite to saturates, aromatics, and carboxyl-bearing resins and asphaltenes increases in that order, with contributions from aromatic C=C and carboxyl groups an order of magnitude higher than those from aliphatic \ce{CH2} and \ce{CH3} \cite{liuQuantitativeMeasurementInteraction2021}, matching the order of the Coulomb interactions of saturates, aromatics and SA on the Kao HYO surface found here. 
The polar sites of the basal surface therefore determine how strongly the clays interact with near-wall molecules: the Kao SIO surface exerts only dispersion, and IMt, with the highest site charge density, has the largest Coulomb contribution to the interaction energy of SA, DMDA and aromatics.


\subsection{External cation sites slow near-wall aromatic and polar molecules}
\label{sec:mobility}

The mobility of near-wall oil molecules varies mainly with clay type (Figure \ref{fig:enmob}\textit{e--g}). The lateral diffusion coefficients of all components decrease from the pore centre towards the walls, with similar values at the pore centre on the three clays, and the reduction is expressed as the ratio $D_\mathrm{w}/D_\mathrm{c}$ (Table \ref{tab:params}). 
BEN, DMDA and SA are almost immobile near MMt and IMt, with ratios of only 0.11--0.18, whereas the ratios on Kao are 0.34--0.77, and BEN is little slowed near either kaolinite surface. 
The slowdown of saturates on all basal surfaces is smaller than that of the aromatic and polar components on the 2:1 clays; among the saturates, C18 and C20 slow down more near the Kao SIO surface (ratios of 0.25--0.30), consistent with the stronger dispersion interaction of the SIO surface with long-chain alkanes (Figure \ref{fig:enmob}\textit{a}).

This division in the near-wall mobility of aromatic and polar components corresponds to whether the basal surface carries external cations.
On the 2:1 clays these components bind to the external cations through cation bridges and cation--$\pi$ interactions, with the Coulomb interaction accounting for more than 40\% of their interaction energy, and the similar ratios on the two 2:1 clays indicate that the near-wall slowdown is related mainly to the presence of cation sites. 
The tighter binding of divalent \ce{Ca^{2+}} compared with \ce{Na+} is expected to contribute, although the ratios on MMt and IMt are similar within the precision of the data. 
The influence of the clay on near-wall organic molecules therefore has two aspects, the extent of the adsorbed layers and the binding at the surface, and the surface sites link the two through the configuration of the contact layer. 
Kao gives the thickest adsorbed layer of DMDA, yet near-wall DMDA retains more than half of its mobility, whereas IMt gives the thinnest layer and the lowest adsorption amount of DMDA, yet near-wall DMDA is almost immobile and is the most strongly anchored (58--68\% against 49\% on Kao HYO). 
Anchoring sets how the contact layer packs: anchored head groups hold the tails tilted away from the surface, so the contact layer is less densely packed, with a first-layer area per DMDA molecule of 1.37 nm$^2$ on IMt against 1.22 nm$^2$ on MMt and 1.03 nm$^2$ on the unanchored Kao SIO surface, and per SA molecule of 1.56 nm$^2$ on the anchoring Kao HYO surface against 1.18 nm$^2$ on Kao SIO (Table \ref{tab:params}). 
A sparse contact layer, with head groups held at a few fixed sites, propagates ordering into the pore less effectively than a dense, uniform one, so the layered region of DMDA is thinner on IMt than on Kao, and that of SA is thinner on Kao HYO than on Kao SIO. 
The clay that anchors DMDA most strongly therefore gives it the thinnest adsorbed layer, and the extent of layering and the near-wall mobility do not follow the same clay order. 
In pores where an organic phase directly contacts clay, such as oil-wet pores rich in 2:1 clays or zones contaminated by non-aqueous phase liquids, the release of near-wall aromatic and polar molecules may therefore depend on the cation sites and not only on the adsorbed-layer thickness; this is a hypothesis to be tested with free-energy or residence-time calculations.

\begin{figure}[H]
\centering\includegraphics[width=0.8\textwidth]{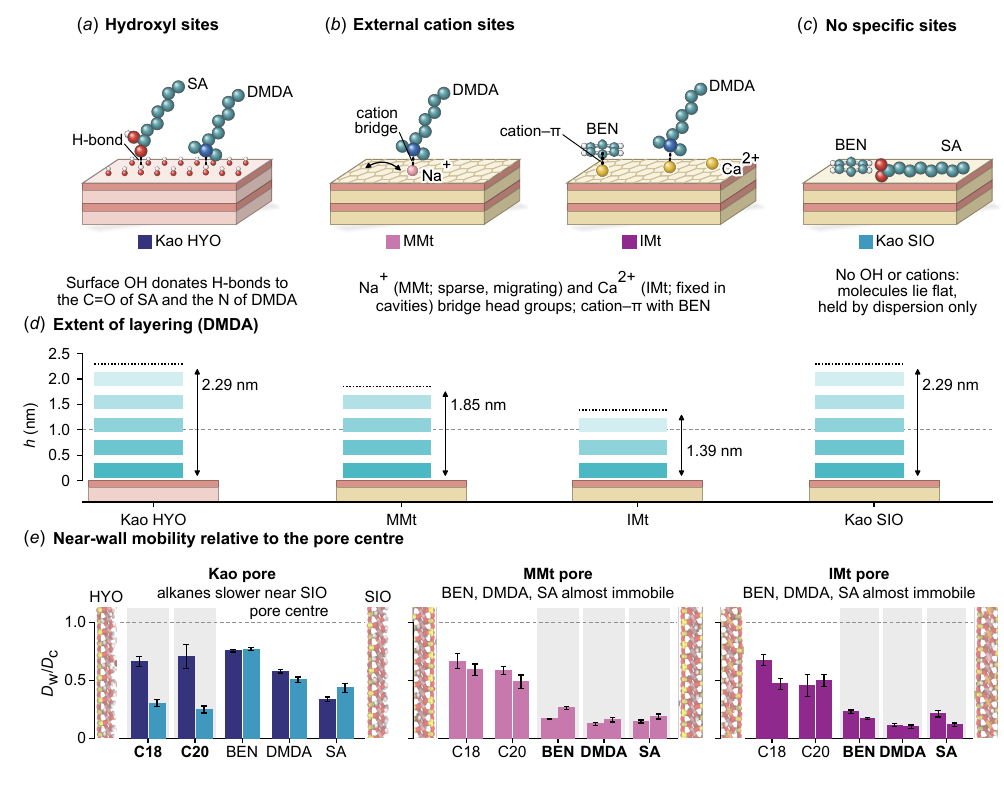}
\caption{Binding sites on the clay basal surfaces and their effects. (\textit{a}) Hydroxyl sites on Kao HYO; (\textit{b}) external cation sites on MMt and IMt; (\textit{c}) no specific sites on Kao SIO. Dotted lines mark hydrogen bonds and cation bridges. (\textit{d}) Adsorption-layer thickness per side $h$ of DMDA (Table \ref{tab:params}). (\textit{e}) Near-wall to pore-centre diffusion ratio $D_\mathrm{w}/D_\mathrm{c}$ near each wall of the three pores; error bars are standard errors.}
\label{fig:mechanism}
\end{figure}

Figure \ref{fig:mechanism} summarises how the three types of binding site act on near-wall oil. 
On the Kao HYO surface, hydroxyls anchor the carbonyl O of SA and the amine N of DMDA through hydrogen bonds (Figure \ref{fig:mechanism}\textit{a}); on the 2:1 clays, external cations bridge the same head groups and bind aromatic rings, with sparse, migrating \ce{Na+} on MMt and \ce{Ca^{2+}} fixed in the ditrigonal cavities of IMt (Figure \ref{fig:mechanism}\textit{b}); the Kao SIO surface offers no specific sites, and all components lie flat on it (Figure \ref{fig:mechanism}\textit{c}). 
Through the configuration of the contact layer, these sites set the extent of layering: DMDA forms the thickest layered region on Kao and the thinnest on IMt, where it is most strongly anchored (Figure \ref{fig:mechanism}\textit{d}). 
The cation sites also hold aromatic and polar molecules almost immobile near both 2:1 clays, whereas near the two Kao surfaces these molecules retain 34--77\% of their pore-centre mobility, and only the long-chain alkanes slow down markedly near the SIO surface (Figure \ref{fig:mechanism}\textit{e}).

\section{Scope and limitations of the models}
\label{sec:limits}

The 30 systems were built, simulated and analysed with one protocol, therefore the observed difference in behaviour can be attributed to the clay surface and the organic molecule interactions, and the comparison identifies which surface sites retain which functional groups. 
The models are idealised: the clay surfaces are dehydrated and the external cations carry no hydration shell, each component is a pure phase. 
The binding modes are therefore those of direct clay--organic contact, the anchored fractions are indicative, and the interaction energies rank the surfaces but are not free energies of adsorption. 
The limitations typical of such simulations are discussed in the perspective article on convergence and best practice in this issue [REF PENDING]
simulations of hydrated surfaces, oil mixtures and replicate trajectories would test whether the site-specific binding found here persists when water and competing components are present.


\section{Conclusions}
\label{sec:conclusion}

Molecular dynamics simulations of ten oil components on the dehydrated basal surfaces of kaolinite, montmorillonite and illite show that sites on the basal surfaces control adsorption amount, binding mode and near-wall mobility, each through a different route. 
The adsorption amount of a single component differs between clays by up to 1.8-fold, whereas the amount within 1.0 nm of the surface differs by no more than 12\%, so the clay order of adsorption follows how far ordered layering extends into the pore and not how densely the first layers are packed.

Binding modes follow the sites that each surface offers (Figure \ref{fig:mechanism}). 
Hydroxyls of the hydroxylated kaolinite surface anchor stearic acid and \textit{N},\textit{N}-dimethyldodecylamine (DMDA) through hydrogen bonds, external cations bridge the same head groups and bind aromatic rings on both 2:1 clays, and the siloxane surface of kaolinite offers no specific sites, so all components lie flat on it. 
The external cations are fixed in the ditrigonal cavities of illite, consistent with its mainly tetrahedral layer charge, but migrate across montmorillonite, whose layer charge lies in the octahedral sheet. 
Lennard-Jones (dispersion) contributions to the interaction energy are similar on all surfaces except for stearic acid, so the differences between the clays arise from Coulomb interactions with the polar sites, which are largest on illite. 
Through the configuration of the contact layer, these sites also set how far layering extends into the pore. 
Anchored head groups hold the tails tilted away from the surface, so the contact layer packs sparsely and propagates ordering less effectively; illite, which anchors DMDA most strongly, therefore gives it the thinnest adsorbed layer.

Near-wall benzene, DMDA and stearic acid retain only 11--18\% of their pore-centre mobility on both 2:1 clays, against 34--77\% on kaolinite. 
The clay that gives the thickest adsorbed layer of DMDA, kaolinite, is therefore not the one that anchors and retards it most, illite. 
Where an organic phase is in direct contact with clay, its retention and release depend on both the extent of the adsorbed layers and the chemistry of the surface sites; whether this holds for hydrated surfaces and oil mixtures remains to be tested.

\dataccess{Final configurations of all systems are available via \href{https://github.com/Erastova-group/MMT_KAO_ILT_Organics}{github.com/Erastova-group/MMT\_KAO\_ILT\_Organics}}

\aucontribute{R.Z.: formal analysis, funding acquisition, investigation, methodology, software, visualization, writing---original draft, writing---review and editing; Y.X.: funding acquisition, supervision, writing---review; H.C.G.: project administration, resources, supervision, writing---review; V.E.: conceptualization, formal analysis, resources, supervision, validation, writing---review and editing.}

\competing{We declare we have no competing interests.}

\funding{This work was supported by the National Natural Science Foundation of China (Nos. 42602168 and 42272149), the Postdoctoral Fellowship Program (Grade C) (GZC20250313) and the National Science and Technology Major Project (2025ZD1403902).}

\ack{This work made use of the facilities of the N8 Centre of Excellence in Computationally Intensive Research (N8 CIR) provided and funded by the N8 research partnership and EPSRC (Grant No. EP/T022167/1). The Centre is co-ordinated by the Universities of Durham, Manchester and York.}

\bibliographystyle{unsrtnat}
\bibliography{refs}

\end{document}


\begin{center}
{\Large\bfseries Supplementary Information}\\[8pt]
{\large \bfseries  Molecular-scale control of organic adsorption and mobility by clay basal-surface chemistry}\\[16pt]
Rixin Zhao$^{1,2,*}$, Yaohui Xu$^{1,2}$, H. Chris Greenwell$^{3}$ and Valentina Erastova$^{4,*}$\\[8pt]
{\small $^{1}$Hubei Key Laboratory of Petroleum Geochemistry and Environment, Yangtze University, Wuhan, Hubei, 430100, China\\
$^{2}$College of Resources and Environment, Yangtze University, Wuhan, Hubei, 430100, China\\
$^{3}$Department of Earth Sciences and Department of Chemistry, Durham University, Durham, DH1 3LE, United Kingdom\\
$^{4}$School of Chemistry, University of Edinburgh, David Brewster Road, Edinburgh, EH9 3FJ, United Kingdom\\[6pt]
$^{*}$Corresponding authors: Rixin Zhao (624023@yangtzeu.edu.cn) and Valentina Erastova (valentina.erastova@ed.ac.uk)}
\end{center}

\hfill \break

\noindent This document contains the following:
\begin{itemize}\itemsep0pt
  \item[S1] Clay model parameters (Table \ref{tab:clay})
  \item[S2] Simulation parameters (Table \ref{tab:sys})
  \item[S3] Equilibration assessment (Figures \ref{fig:dynden} and \ref {fig:final})
  \item[S4] Adsorption layers, accessible surface area and adsorption amount (Figure \ref{fig:profiles}, Table \ref{tab:perarea})
  \item[S5] Orientation, anchoring and adsorption sites in the first adsorption layer (Figures \ref{fig:criteria}, \ref{fig:orient_si}, \ref{fig:sites_si}, and Table \ref{tab:anchor})
  \item[S6] Interaction energies (Table \ref{tab:coul_split})
  \item[S7] Lateral diffusion coefficients
  \item[S8] Pore-scale extrapolation of the adsorption-layer thickness (Table \ref{tab:geometry})
\end{itemize}
\clearpage

\section{Clay model parameters}
\label{si:clay}

The compositions of the three clay models are listed in Table \ref{tab:clay}. Kaolinite was built from the ideal unit cell without isomorphic substitution, with initial coordinates taken from the literature \cite{Bish1993}; montmorillonite and illite were generated with ClayCode \cite{pollakModelingRealisticClay2024}. Each clay consists of three stacked layers, with unit-cell compositions
\begin{align*}
\text{Kao:}&\ \ce{Al4Si4O10(OH)8},\\
\text{MMt:}&\ \ce{Si8[Al_{3.00}Fe^{III}_{0.43}Mg_{0.57}]O20(OH)4},\\
\text{IMt:}&\ \ce{(Si_{6.77}Al_{1.23})[Al_{2.74}Fe^{III}_{0.83}Mg_{0.40}Fe^{II}_{0.03}]O20(OH)4}.
\end{align*}

\begin{table}[H]
\centering
\caption{Compositions of the three clay models. External cations are cations within 0.6 nm of the basal O plane.}
\label{tab:clay}
\footnotesize
\setlength{\tabcolsep}{3pt}
\begin{tabular}{@{}>{\raggedright\arraybackslash}p{2.9cm}>{\raggedright\arraybackslash}p{3.0cm}>{\raggedright\arraybackslash}p{4.8cm}>{\raggedright\arraybackslash}p{4.8cm}@{}}
\toprule
 & Kao & MMt & IMt \\
\midrule
Supercell & $12\times7\times3$ (TO) & $7\times5\times3$ (TOT) & $7\times5\times3$ (TOT) \\
Basal dimensions / nm & $6.23\times6.30$ & $3.64\times4.48$ & $3.65\times4.53$ \\
Layer charge / e\,(unit cell)$^{-1}$ & 0 & $-0.57$ (octahedral) & $-1.66$ (tetrahedral $-1.23$, octahedral $-0.43$) \\
Interlayer & -- & 24 \ce{Na+}, 8 \ce{Ca^{2+}}, 488 \ce{H2O} & 96 \ce{K+}, 6 \ce{Mg^{2+}}, 4--7 \ce{Ca^{2+}} \\
External cations (upper/lower) & none & 6 \ce{Na+} + 3 \ce{Ca^{2+}} / 6 \ce{Na+} + 1 \ce{Ca^{2+}} & 12--16 \ce{Ca^{2+}} per surface \\
External surfaces & HYO-surface hydroxyls 12.8 nm$^{-2}$ & 0.49--0.73 e\,nm$^{-2}$ & 1.5--1.9 e\,nm$^{-2}$ \\
\bottomrule
\end{tabular}
\end{table}


\section{Simulation parameters}
\label{si:md}

The number of oil molecules, the pore width and the charge set of each system are listed in Table \ref{tab:sys}; the other simulation settings are given in Section\mref{sec:md} of the main text. Bonded and Lennard-Jones parameters of the oil molecules are CHARMM36/CGenFF, and all clay--oil cross interactions used the Lorentz--Berthelot combining rules. Partial charges are RESP charges derived as described in the main text, except for the two asphaltenes (CGenFF charges in all systems) and for C8, C12, BEN and NAP on IMt, whose trajectories were run with CGenFF charges. For C8, C12 and NAP on IMt the interaction energies were recalculated with RESP charges on the same coordinates (Section \ref{si:energy}); the CGenFF and RESP charges of BEN differ by at most 0.013 e. Atomic charges are provided with the input files.

\begin{table}[H]
\centering
\caption{Simulation parameters of each system. $N$ is the number of oil molecules; $d$ is the pore width between the basal O planes of the two walls after equilibration; $q$ is the charge set of the oil (R, RESP; C, CGenFF; C$^{*}$, trajectory with CGenFF charges and interaction energies recalculated with RESP charges).}
\label{tab:sys}
\small
\setlength{\tabcolsep}{4pt}
\begin{tabular}{@{}llrrc@{\hspace{6pt}}c@{\hspace{6pt}}llrrc@{}}
\toprule
Component & Clay & $N$ & $d$ / nm & $q$ && Component & Clay & $N$ & $d$ / nm & $q$ \\
\cmidrule{1-5}\cmidrule{7-11}
C8 & Kao & 2100 & 14.8 & R && DMDA & Kao & 1250 & 14.7 & R \\
 & MMt & 750 & 12.8 & R &&  & MMt & 450 & 12.7 & R \\
 & IMt & 711 & 11.9 & C$^{*}$ &&  & IMt & 413 & 11.5 & R \\
C12 & Kao & 1500 & 14.8 & R && SA & Kao & 1100 & 15.4 & R \\
 & MMt & 535 & 12.7 & R &&  & MMt & 400 & 13.5 & R \\
 & IMt & 501 & 11.7 & C$^{*}$ &&  & IMt & 369 & 12.0 & R \\
C18 & Kao & 1040 & 14.6 & R && ASPO & Kao & 405 & 16.0 & C \\
 & MMt & 370 & 12.6 & R &&  & MMt & 140 & 12.8 & C \\
 & IMt & 337 & 11.2 & R &&  & IMt & 111 & 10.4 & C \\
C20 & Kao & 950 & 14.6 & R && ASNP & Kao & 415 & 16.6 & C \\
 & MMt & 340 & 12.7 & R &&  & MMt & 140 & 12.4 & C \\
 & IMt & 307 & 11.4 & R &&  & IMt & 111 & 10.6 & C \\
BEN & Kao & 3800 & 15.1 & R &&  & & & & \\
 & MMt & 1360 & 12.7 & R &&  & & & & \\
 & IMt & 1319 & 12.5 & C &&  & & & & \\
NAP & Kao & 3090 & 17.1 & R &&  & & & & \\
 & MMt & 1100 & 14.4 & R &&  & & & & \\
 & IMt & 1061 & 13.9 & C$^{*}$ &&  & & & & \\
\bottomrule
\end{tabular}
\end{table}


\section{Equilibration assessment}
\label{si:equil}

\begin{figure}[H]
\centering
\includegraphics[width=\textwidth]{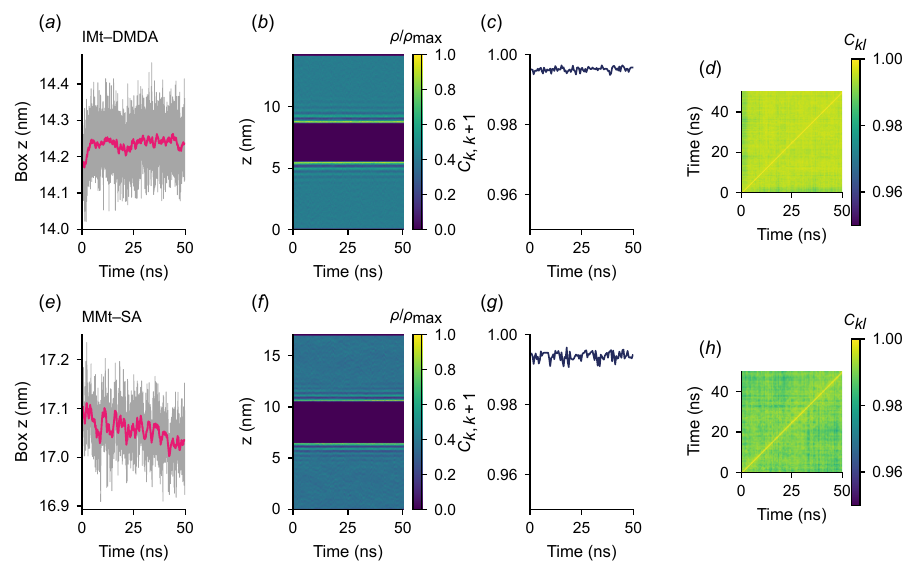}
\caption{Equilibration assessment with DynDen: (a--d) IMt--DMDA; (e--h) MMt--SA. (a, e) Box dimension along $z$ as a function of time; grey lines are frame-by-frame values and coloured lines are 1 ns running averages. (b, f) Time evolution of the oil mass-density profile along $z$ (normalised by its maximum, with the clay layer centred). (c, g) Correlation coefficients of the oil density profiles between adjacent 0.5 ns blocks. (d, h) Correlation coefficients of the oil density profiles between all pairs of blocks.}
\label{fig:dynden}
\end{figure}

Whether the simulated systems had reached equilibrium was assessed from the time evolution of the linear density profiles analysed with the DynDen software \cite{degiacomiDynDenAssessingConvergence2021}. DynDen divides the trajectory into equal time blocks, computes the mean density profile $\boldsymbol{\rho}_k$ of each block, and then computes the Pearson correlation coefficient between the density profiles of different blocks:
\begin{equation}
C_{kl}=\frac{\sum_{n}\left(\rho_{k,n}-\bar\rho_k\right)\left(\rho_{l,n}-\bar\rho_l\right)}{\sqrt{\sum_n\left(\rho_{k,n}-\bar\rho_k\right)^2}\sqrt{\sum_n\left(\rho_{l,n}-\bar\rho_l\right)^2}},
\label{eq:dynden}
\end{equation}
where $n$ is the bin index along $z$ and $\bar\rho_k$ is the mean over the bins of block $k$. When $C_{k,k+1}$ between adjacent blocks stays close to 1 and $C_{kl}$ between all later blocks is close to 1, the density profile no longer changes with time. Two polar systems with the strongest near-wall interactions, IMt--DMDA and MMt--SA, are shown as examples (Fig. \ref{fig:dynden}): frames were taken every 10 ps, the $z$ direction was divided into 400 bins (about 0.04 nm), each block was 0.5 ns long, and the clay layer was centred before analysis. The oil density profiles of both systems became stable early in the simulation, and the positions and intensities of the near-wall adsorption layers remained unchanged throughout the 50 ns (Fig. \ref{fig:dynden}b, f); after 10 ns, the correlation coefficients between adjacent blocks were no lower than 0.994 for IMt--DMDA and 0.991 for MMt--SA, and those between all pairs of blocks were no lower than 0.99 and 0.98, respectively (Fig. \ref{fig:dynden}c, d, g, h); the mean box height in the analysis window (last 5 ns) differed from that in the preceding 5 ns by no more than 0.1\%.

In addition to the DynDen analysis, the drifts of the box height and system density within the analysis window were below 1\% for all 30 systems.

\begin{figure}[H]
\centering
\includegraphics[width=\textwidth]{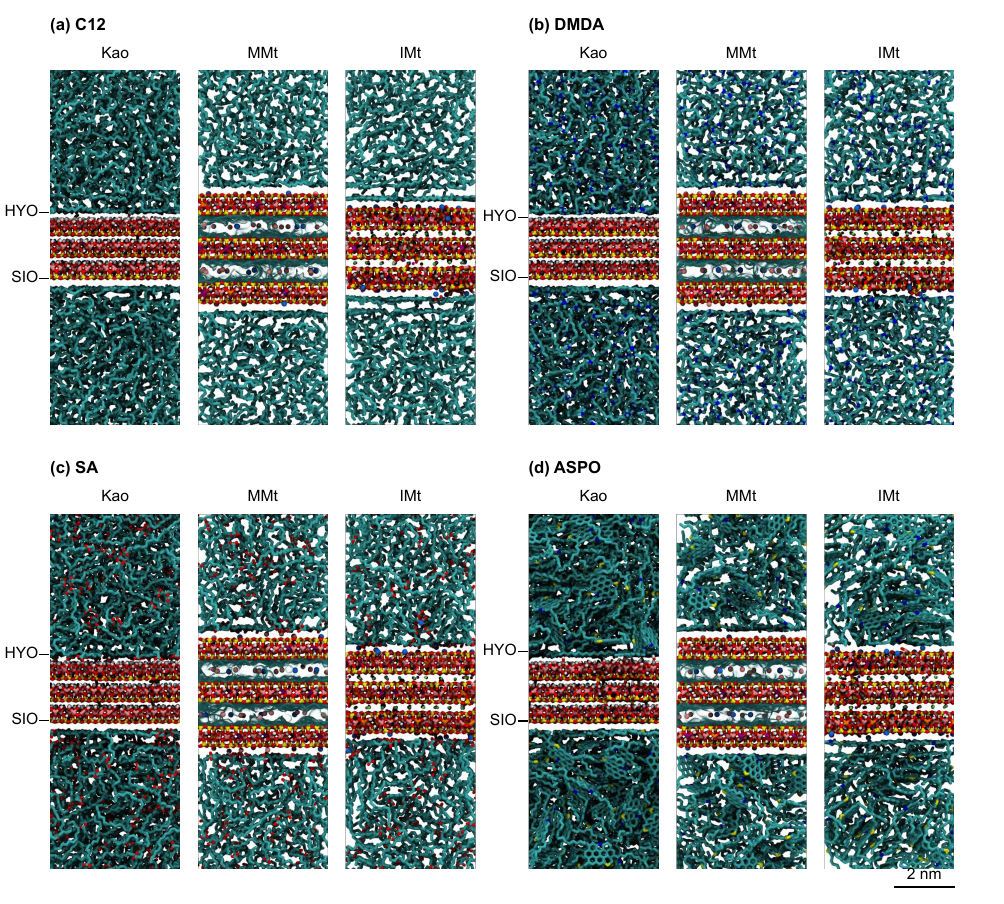}
\caption{Final configurations of C12, DMDA, SA and ASPO on Kao, MMt and IMt. Each panel shows the final frame of the production run viewed along the $x$ axis. HYO and SIO label the two basal surfaces of Kao. Colours are as in Figure \mref{fig:model} of the main text, and hydrogen atoms of the oil molecules are omitted. }
\label{fig:final}
\end{figure}

Figure \ref{fig:final} shows the final configurations of C12, DMDA, SA and ASPO on the three clays.

\section{Adsorption layers and accessible surface area}
\label{si:layers}

\begin{figure}[H]
\centering
\includegraphics[width=\textwidth]{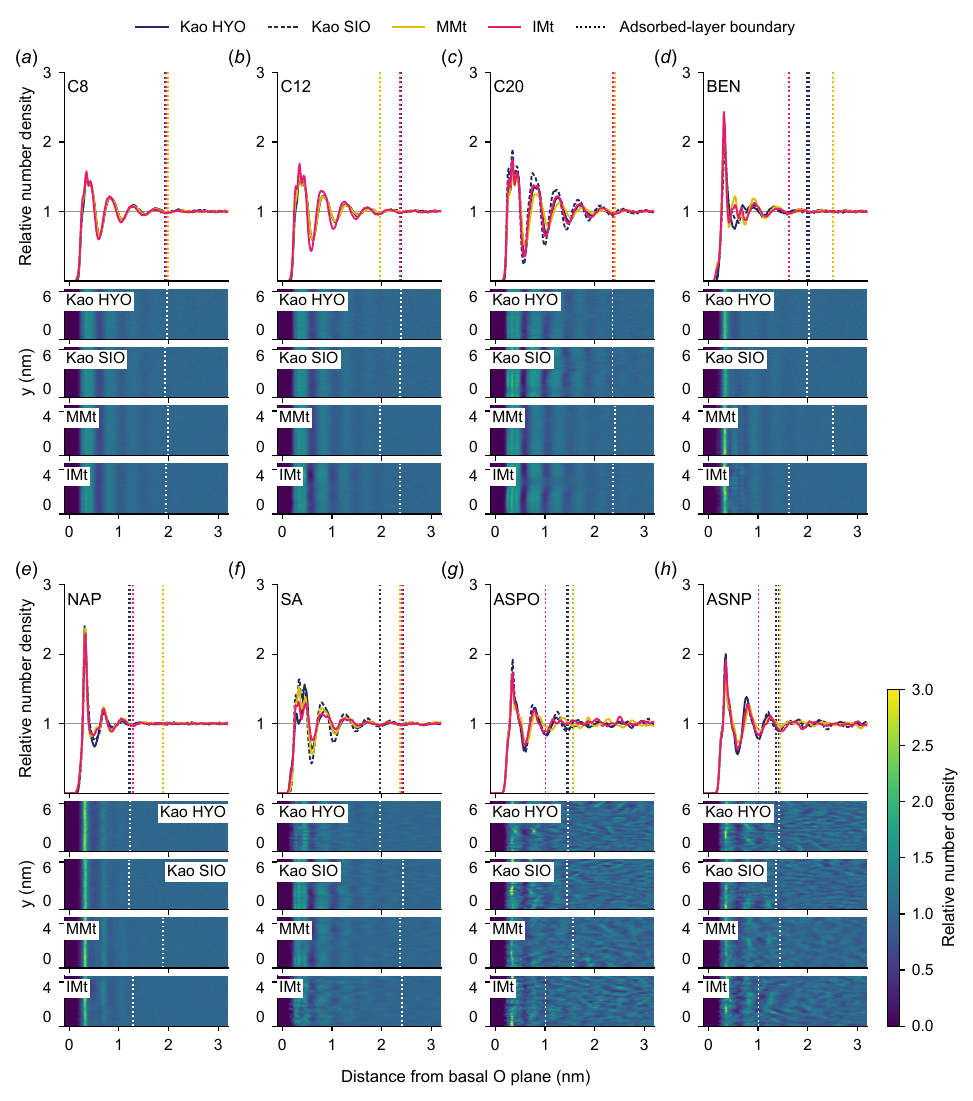}
\caption{Relative number density distributions (top) and two-dimensional number density distributions of the adsorption layers on the four basal surfaces (bottom) of the eight components not shown in Figure \mref{fig:ads} of the main text: (a) C8; (b) C12; (c) C20; (d) BEN; (e) NAP; (f) SA; (g) ASPO; (h) ASNP. The horizontal axis is the distance from the basal O plane, and dotted lines mark the outer boundaries of the adsorption layers.}
\label{fig:profiles}
\end{figure}

\paragraph{Identification of adsorption layers.} Density profiles were calculated and adsorption layers identified as in our previous work \cite{zhaoRevealingCrucialEffects2024,zhaoMolecularDynamicsQuantitative2024}; the criteria are given in Section \mref{sec:analysis}(\mref{sec:adsorption}) of the main text. The specific treatment in this work was as follows: for the 2:1 clays, the density profiles on the two sides were aligned and averaged before the layers were identified, whereas the layers on the two basal surfaces of Kao were identified separately; the two asphaltenes show frozen stacking fluctuations in the middle of the pore, so their number of layers was judged only from the two-dimensional number density distributions. The adsorption-layer thickness $h$ is the distance from the onset of the oil density to the outer boundary of the outermost adsorption layer. Figure \ref{fig:profiles} shows the density profiles, layer boundaries and two-dimensional number density distributions of the eight components not shown in Figure \mref{fig:ads} of the main text.

\paragraph{Accessible surface area.} The adsorption amount per unit area, $C_\mathrm{a}$, is normalised by the accessible surface area of the clay basal surface, calculated with the Shrake--Rupley algorithm \cite{Shrake1973}:
\begin{equation}
A_\mathrm{acc}=\sum_{i}4\pi\left(R_i+r_\mathrm{p}\right)^{2}\frac{n_i}{N_\mathrm{p}},
\label{eq:sasa}
\end{equation}
where the sum runs over the atoms of the clay framework; $R_i$ is the van der Waals radius of atom $i$ (Al 0.184, Si 0.210, Mg 0.173, Fe 0.244, O 0.152 and H 0.120 nm \cite{mantinaConsistentVanWaals2009}); $r_\mathrm{p}=0.20$ nm is the probe radius; $N_\mathrm{p}=1000$ is the number of sampling points uniformly distributed on the expanded sphere of each atom; and $n_i$ is the number of these points that do not fall within the expanded sphere (radius $R_j+r_\mathrm{p}$) of any other atom and that lie on the side of the basal surface concerned (from 0.45 nm below to 1.0 nm above the basal O plane). Periodic boundaries were applied in the basal plane, and exchangeable cations were not included.

\paragraph{Adsorption amount per molecule and total adsorption-layer thickness.} Table \ref{tab:perarea} gives the adsorption amount of Table \mref{tab:params} of the main text per molecule and the total thickness $H$ of the adsorption layers on both walls. The clay order of a given component is the same in both units, because the same molecule is compared on the three clays, but the order between components is not: $C_\mathrm{a}$ in mg\,m$^{-2}$ rises with carbon number from C8 to C18 because the molar mass rises, whereas the number of molecules per nm$^{2}$ falls from about 6 to about 3.5 from C8 to C20 on all three clays.

\begin{table}[H]
\centering
\caption{Adsorption amount in mass and in molecules per unit area, and total adsorption-layer thickness $H$, of the 30 systems. $C_\mathrm{a}$ in mg\,m$^{-2}$ is the value of Table \mref{tab:params} of the main text; $C_\mathrm{a}$ in nm$^{-2}$ is $C_\mathrm{a}N_\mathrm{A}/M$ with the molar mass $M$ in g\,mol$^{-1}$; $H$ is the total adsorption-layer thickness on both walls, the sum of the two cut-off positions measured from the basal O planes, and is therefore slightly larger than $2h$, which is measured from the onset of the oil density (Table \mref{tab:params} of the main text). Columns give Kao, MMt and IMt in this order.}
\label{tab:perarea}
\footnotesize
\setlength{\tabcolsep}{3.5pt}
\begin{tabular}{@{}lrrrrrrrrrr@{}}
\toprule
 & & \multicolumn{3}{c}{$C_\mathrm{a}$ / mg\,m$^{-2}$} & \multicolumn{3}{c}{$C_\mathrm{a}$ / nm$^{-2}$} & \multicolumn{3}{c}{$H$ / nm} \\
\cmidrule(lr){3-5}\cmidrule(lr){6-8}\cmidrule(lr){9-11}
Component & $M$ & Kao & MMt & IMt & Kao & MMt & IMt & Kao & MMt & IMt \\
\midrule
C8 & 114.2 & 1.147 & 1.201 & 1.153 & 6.05 & 6.33 & 6.08 & 3.9 & 4.0 & 3.9 \\
C12 & 170.3 & 1.520 & 1.275 & 1.530 & 5.37 & 4.51 & 5.41 & 4.8 & 3.9 & 4.7 \\
C18 & 254.5 & 1.949 & 1.704 & 1.628 & 4.61 & 4.03 & 3.85 & 5.7 & 5.0 & 4.9 \\
C20 & 282.6 & 1.636 & 1.672 & 1.621 & 3.49 & 3.56 & 3.45 & 4.7 & 4.8 & 4.7 \\
BEN & 78.1 & 1.434 & 1.952 & 1.153 & 11.06 & 15.05 & 8.89 & 4.0 & 5.0 & 3.2 \\
NAP & 128.2 & 0.959 & 1.655 & 1.026 & 4.51 & 7.78 & 4.82 & 2.4 & 3.8 & 2.6 \\
DMDA & 213.4 & 1.655 & 1.362 & 0.998 & 4.67 & 3.84 & 2.82 & 4.9 & 4.0 & 3.1 \\
SA & 284.5 & 1.658 & 1.827 & 1.845 & 3.51 & 3.87 & 3.91 & 4.4 & 4.7 & 4.8 \\
ASPO & 848.4 & 1.213 & 1.381 & 0.750 & 0.86 & 0.98 & 0.53 & 2.9 & 3.1 & 2.0 \\
ASNP & 829.4 & 1.128 & 1.206 & 0.759 & 0.82 & 0.88 & 0.55 & 2.8 & 2.9 & 2.0 \\
\bottomrule
\end{tabular}
\end{table}

\section{Orientation, anchoring and adsorption sites in the first adsorption layer}
\label{si:l1}

\begin{figure}[H]
\centering
\includegraphics[width=\textwidth]{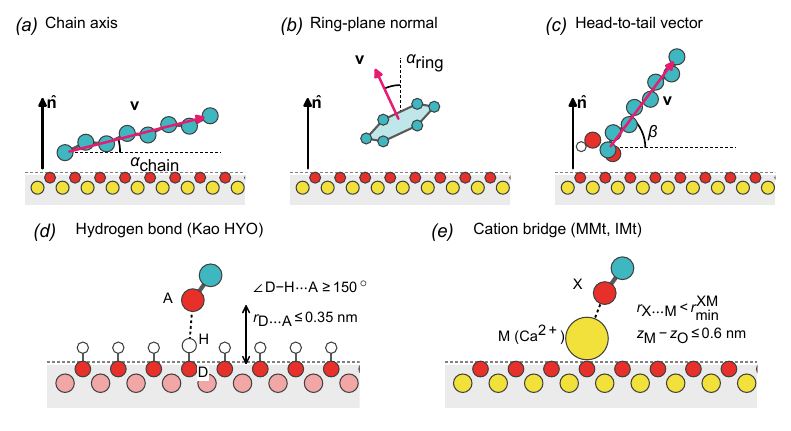}
\caption{Schematic of the orientation vectors and anchoring criteria. (a) Alkane chain axis and chain-axis tilt angle $\alpha_\mathrm{chain}$; (b) normal of the fitted aromatic-ring plane and ring-plane tilt angle $\alpha_\mathrm{ring}$; (c) head-to-tail vector and elevation angle $\beta$; (d) a hydroxyl of the Kao HYO surface donating a hydrogen bond to a carbonyl O; (e) a carbonyl O bridged by an external cation.}
\label{fig:criteria}
\end{figure}

\begin{figure}[H]
\centering
\includegraphics[width=\textwidth]{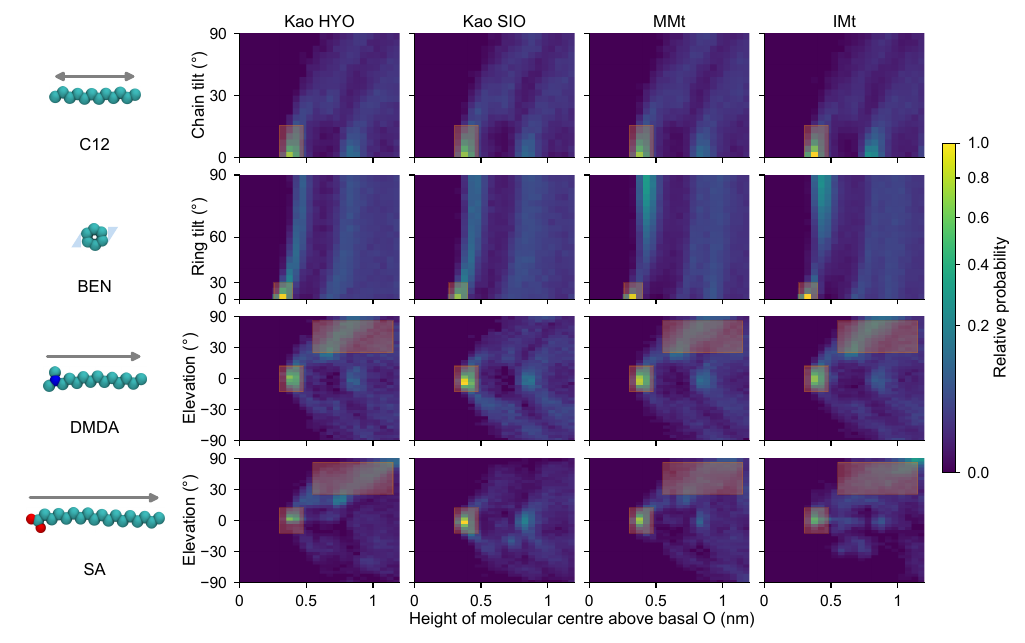}
\caption{Orientation angle--height distributions of C12, BEN, DMDA and SA on the four basal surfaces. The horizontal axis is the height of the molecular centre above the basal O plane; the vertical axis is the chain-axis tilt angle (C12), the ring-plane tilt angle (BEN) and the elevation angle of the head-to-tail vector (DMDA and SA; positive values indicate the tail pointing into the oil phase), scaled to equal solid angles; the colour scale is the row-normalised relative probability (square-root scale). Molecular sketches and the vectors used are shown at the start of each row, and boxes mark the flat-lying contact layer and the region of upward-tilted tails after anchoring.}
\label{fig:orient_si}
\end{figure}

\paragraph{Orientation.} With the outward normal of the basal surface denoted by the unit vector $\hat{\mathbf{n}}$ and the molecular vector by $\mathbf{v}$, the orientation cosine is
\begin{equation}
\cos\theta=\frac{\mathbf{v}\cdot\hat{\mathbf{n}}}{|\mathbf{v}|}.
\label{eq:cos}
\end{equation}
The vector $\mathbf{v}$ for each class of molecules is defined in Fig. \ref{fig:criteria}a--c: for alkanes, the line joining the two terminal methyl C atoms (chain axis); for benzene and naphthalene, the normal of the plane fitted to all aromatic C atoms; for asphaltenes, the normal of the plane fitted to the fused-ring core (aromatic C and ring N), where the normal of the fitted plane is the singular vector with the smallest singular value from singular value decomposition of the centred atomic coordinates; and for SA and DMDA, the vector from the carboxyl C to the terminal methyl C and from N to the farthest methyl C, respectively (head-to-tail vectors). The angles in figure \ref{fig:orient_si} are
\begin{equation}
\alpha_\mathrm{chain}=\arcsin|\cos\theta|,\qquad
\alpha_\mathrm{ring}=\arccos|\cos\theta|,\qquad
\beta=\arcsin(\cos\theta),
\label{eq:angles}
\end{equation}
that is, the chain-axis tilt angle, the ring-plane tilt angle (both with $0^\circ$ denoting lying flat) and the head-to-tail elevation angle ($\beta>0$ indicates the tail pointing into the oil phase). The distributions were binned at $7.5^\circ$, and the vertical axis was scaled to equal solid angles so that random orientations are uniformly distributed along it. Flat-lying and edge-on benzene refer to $\alpha_\mathrm{ring}<30^\circ$ and $\alpha_\mathrm{ring}>60^\circ$, respectively, counted only in the contact layer, in which the molecular centre lies within 0.40 nm of the basal O plane; for random orientations, the probability of $\alpha_\mathrm{ring}<30^\circ$ is $1-\cos30^\circ\approx13\%$.

\paragraph{Anchoring criteria.} A heteroatom-bearing molecule was counted as anchored if it satisfied either of the following conditions (Fig. \ref{fig:criteria}d, e):
\begin{align}
&\text{hydrogen bond:}\quad r_{\mathrm{D}\cdots\mathrm{A}}\le0.35\,\mathrm{nm}\ \ \text{and}\ \ \angle\,\mathrm{D{-}H}\cdots\mathrm{A}\ge150^\circ, \label{eq:hb}\\
&\text{cation bridge:}\quad r_{\mathrm{X}\cdots\mathrm{M}}<r_\mathrm{min}^{\mathrm{XM}},\qquad z_\mathrm{M}-z_\mathrm{O}\le0.6\,\mathrm{nm}. \label{eq:cb}
\end{align}
In Eq. \eqref{eq:hb}, the donor D is a hydroxyl O of the Kao HYO surface (with the acceptor A being an O, N or S atom of the molecule) or the hydroxyl O of SA (with a surface O as the acceptor). In Eq. \eqref{eq:cb}, X is a heteroatom of the molecule, M is an external cation, and $z_\mathrm{M}-z_\mathrm{O}$ is the height of the cation above the basal O plane; $r_\mathrm{min}^{\mathrm{XM}}$ is the first minimum of the X--M radial distribution function, and only atom pairs whose first peak lies within 0.31 nm were counted as direct coordination. The criteria used for each atom pair are listed in Table \ref{tab:anchor}.

\begin{table}[H]
\centering
\caption{Anchoring criteria. The cut-off distance of the cation bridge is the first minimum of the X--M radial distribution function.}
\label{tab:anchor}
\small
\begin{tabular}{@{}l>{\raggedright\arraybackslash}p{5.6cm}l@{}}
\toprule
Anchoring mode & Atom pair & Criterion \\
\midrule
Hydrogen bond & Kao HYO-surface hydroxyl O--H$\cdots$molecular O, N, S & $r_{\mathrm{D}\cdots\mathrm{A}}\le0.35$ nm, $\angle\,\mathrm{D{-}H}\cdots\mathrm{A}\ge150^\circ$ \\
 & SA hydroxyl O--H$\cdots$surface O & same as above \\
\midrule
Cation bridge & SA carbonyl O--\ce{Ca^{2+}} & $r<0.328$ nm \\
 & SA carbonyl O--\ce{Na+} & $r<0.322$ nm \\
 & DMDA N--\ce{Ca^{2+}}, N--\ce{Na+} & $r<0.342$ nm \\
 & ASPO pyridine N--\ce{Ca^{2+}} & $r<0.303$ nm \\
 & ASPO pyridine N--\ce{Na+} & $r<0.322$ nm \\
 & ASPO S--\ce{Ca^{2+}} & $r<0.398$ nm \\
\midrule
 & all cations above & height above the basal O plane $\le0.6$ nm \\
\bottomrule
\end{tabular}
\end{table}
The anchored fraction is
\begin{equation}
f_\mathrm{anc}=\frac{N_\mathrm{anc}}{N(\mathrm{L1}\cup\mathrm{anc})},
\label{eq:fanc}
\end{equation}
where the denominator is the union of the first-layer molecules and the anchored molecules; molecules satisfying more than one condition were classified in the order HYO hydrogen bond, \ce{Ca^{2+}} bridge, \ce{Na+} bridge.

\begin{figure}[H]
\centering
\includegraphics[width=\textwidth]{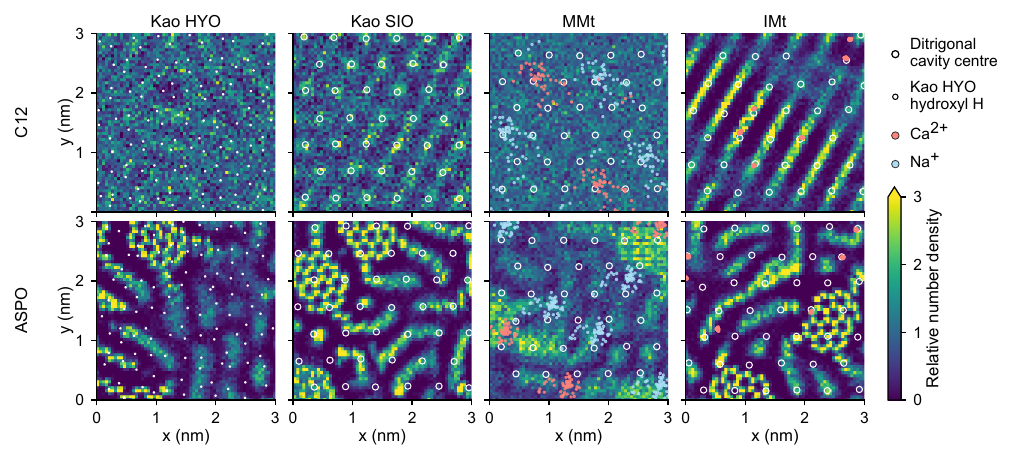}
\caption{Two-dimensional number density distributions of the first layers of C12 and ASPO on the four basal surfaces ($3\times3$ nm$^2$ windows; upper basal surface for MMt and IMt), normalised by the mean over the whole basal surface, with the overlays and height cut-offs of Figure \mref{fig:anchsites}\textit{b} of the main text.}
\label{fig:sites_si}
\end{figure}

\paragraph{Two-dimensional density distributions and adsorption sites.} The two-dimensional number density of the first layer is
\begin{equation}
\rho_\mathrm{2D}(x,y)=\frac{\langle N(x,y)\rangle}{\Delta x\,\Delta y},
\label{eq:rho2d}
\end{equation}
where $\langle N(x,y)\rangle$ is the time-averaged number of oil heavy atoms below the height cut-off that fall in the in-plane grid cell $(x,y)$, and $\Delta x=\Delta y=0.05$ nm; in Figure \mref{fig:anchsites}\textit{b} of the main text and figure \ref{fig:sites_si}, the maps are normalised by the mean over the whole basal surface and show the upper basal surface of MMt and IMt. For each component, the maximum of the first-layer outer boundaries on the different basal surfaces was used as a common height cut-off (0.61 nm for BEN and C12, and 0.63 nm for SA, DMDA and ASPO), and the lateral drift of the clay layer was removed. The centres of the ditrigonal cavities were taken as the in-plane coordinates of the octahedral hydroxyl O atoms corresponding to the tetrahedral sheet adjacent to the external basal surface (nearest-neighbour spacing 0.49--0.50 nm). The positional preference of the cations is expressed by the median distance to the nearest cavity centre and compared with the expected value for random in-plane points (0.19 nm); the range of cation migration is expressed by the maximum lateral displacement of individual ions within the analysis window relative to their positions at the start of the window.

\paragraph{Radial distribution functions.} The central atoms were the SA carbonyl O, the heteroatoms of DMDA and ASPO, and the benzene ring centre, and the target atoms were the external cations and the hydroxyl H of the Kao HYO surface:
\begin{equation}
g(r)=\frac{\langle n(r)\rangle}{4\pi r^{2}\,\Delta r\,\rho_\mathrm{t}},
\label{eq:gr}
\end{equation}
where $\langle n(r)\rangle$ is the mean number of target atoms between $r$ and $r+\Delta r$ around each central atom, $\Delta r=0.005$ nm, and $\rho_\mathrm{t}$ is the number of target atoms divided by the volume of the simulation box; frames were taken every 20 ps. Because the target atoms are distributed only near the basal surface, the absolute values of $g(r)$ are much greater than 1.

\section{Interaction energies}
\label{si:energy}

Interaction energies were calculated by extracting three subsystems, the oil, the clay and the oil plus clay, from the topology file of each system and recalculating their energies over the analysis window:
\begin{equation}
E_\mathrm{int}=E(\mathrm{oil}\cup\mathrm{clay})-E(\mathrm{oil})-E(\mathrm{clay}),
\label{eq:eint}
\end{equation}
where $E$ is the LJ or Coulomb energy (calculated with PME) of the corresponding subsystem. The interaction energies were divided by the projected area of the basal surface; for kaolinite, the HYO and SIO sides were separated according to the half-pore in which the centre of mass of each oil molecule lay. To distinguish whether the Coulomb interaction comes from the clay layer or from the external cations, the real-space part of the Coulomb interaction on the two 2:1 clays was further split into oil--clay-layer and oil--external-cation contributions (Table \ref{tab:coul_split}).
For IMt C8, C12 and NAP, whose trajectories were run with CGenFF charges, the interaction energies were recalculated with RESP charges on the same coordinates (Table \ref{tab:sys}).

\begin{table}[H]
  \centering
  \caption{Contributions to the oil--clay Coulomb interaction energy on the two 2:1 clays (kJ\,mol$^{-1}$\,nm$^{-2}$, averaged over the two surfaces). The clay-layer and external-cation contributions are the real-space part of the PME Coulomb energy, summed over atom pairs within the 1.2 nm cut-off. The reciprocal-space part is computed on the PME grid for all charges together and cannot be assigned to atom pairs; it is given as a separate column, so that the three contributions add up to the total Coulomb energy (within rounding).}
  \label{tab:coul_split}
  \small
  \begin{tabular}{lrrrrrrrr}
    \toprule
     & \multicolumn{4}{c}{MMt} & \multicolumn{4}{c}{IMt} \\
    \cmidrule(lr){2-5}\cmidrule(lr){6-9}
    Component & \begin{tabular}[b]{@{}c@{}}Clay\\layer\end{tabular} & \begin{tabular}[b]{@{}c@{}}External\\cations\end{tabular} & \begin{tabular}[b]{@{}c@{}}Reciprocal\\space\end{tabular} & \begin{tabular}[b]{@{}c@{}}Coulomb\\total\end{tabular} & \begin{tabular}[b]{@{}c@{}}Clay\\layer\end{tabular} & \begin{tabular}[b]{@{}c@{}}External\\cations\end{tabular} & \begin{tabular}[b]{@{}c@{}}Reciprocal\\space\end{tabular} & \begin{tabular}[b]{@{}c@{}}Coulomb\\total\end{tabular} \\
    \midrule
    C8 & $-2.6$ & $0.2$ & $0.7$ & $-1.7$ & $-5.2$ & $3.5$ & $1.2$ & $-0.5$ \\
    C12 & $-0.2$ & $-0.7$ & $-0.4$ & $-1.4$ & $-1.0$ & $1.1$ & $0.7$ & $0.8$ \\
    C18 & $4.4$ & $-2.4$ & $-2.7$ & $-0.8$ & $7.1$ & $-6.1$ & $-3.0$ & $-2.1$ \\
    C20 & $4.7$ & $-2.5$ & $-2.9$ & $-0.8$ & $8.2$ & $-6.6$ & $-3.4$ & $-1.8$ \\
    BEN & $-17$ & $-27$ & $4.3$ & $-40$ & $-18$ & $-56$ & $-7.8$ & $-81$ \\
    NAP & $-17$ & $-19$ & $2.2$ & $-34$ & $-20$ & $-31$ & $-9.2$ & $-60$ \\
    DMDA & $3.4$ & $-29$ & $-7.9$ & $-33$ & $12$ & $-72$ & $-16$ & $-76$ \\
    SA & $20$ & $-122$ & $-28$ & $-130$ & $-41$ & $-342$ & $-149$ & $-533$ \\
    ASPO & $-14$ & $-11$ & $5.6$ & $-19$ & $-19$ & $-30$ & $-9.6$ & $-59$ \\
    ASNP & $-17$ & $5.4$ & $6.9$ & $-4.5$ & $-29$ & $10$ & $-2.4$ & $-21$ \\
    \bottomrule
  \end{tabular}
\end{table}


\section{Lateral diffusion coefficients}
\label{si:diffusion}

The diffusion analysis used the last 2.5 ns of the analysis window (5 ns for SA and ASNP on Kao), with frames every 2 ps, after removing the lateral drift of the clay layer. Molecules were assigned to slices according to the distance of their centre of mass from the basal O plane at the time origin. Because the basal surfaces of the 2:1 clays are small, the oil in a thin layer can slide collectively relative to the clay; the mean-squared displacement was therefore calculated after subtracting the mean lateral displacement of the $n$ molecules in the same slice on the same side:
\begin{equation}
\mathrm{MSD}_\parallel(t)=\left\langle\frac{1}{n-1}\sum_{k=1}^{n}\left|\Delta\mathbf{r}_{xy,k}(t)-\overline{\Delta\mathbf{r}_{xy}}(t)\right|^{2}\right\rangle,\qquad D_\parallel=\frac{1}{4}\frac{\mathrm{d}\,\mathrm{MSD}_\parallel}{\mathrm{d}t},
\label{eq:msd}
\end{equation}
where $\Delta\mathbf{r}_{xy,k}(t)$ is the in-plane displacement of molecule $k$ over the lag time $t$, $\overline{\Delta\mathbf{r}_{xy}}$ is the mean in-plane displacement of the $n$ molecules, and $\langle\cdot\rangle$ denotes the average over time origins; $D_\parallel$ was obtained from a linear fit over 20--100 ps. Slices with fewer than 2000 molecule--time-origin pairs are not reported. The ratio of the near-wall to the pore-centre diffusion coefficient in Table \mref{tab:params} of the main text is
\begin{equation}
\frac{D_\mathrm{w}}{D_\mathrm{c}}=\frac{\overline{D_\parallel}\,(z<0.6\,\mathrm{nm})}{\overline{D_\parallel}\,(|z-z_\mathrm{mid}|<1\,\mathrm{nm})},
\label{eq:dratio}
\end{equation}
where $z$ is the distance of the molecular centre of mass from the basal O plane and $z_\mathrm{mid}$ is the pore midplane; the numerator is the mean over the thin slices (0.1 nm) within 0.6 nm of the wall, and the denominator is the mean over the slices within 1 nm of the pore midplane.


\section{Pore-scale extrapolation of the adsorption-layer thickness}
\label{si:geometry}

In our previous work \cite{zhaoMolecularDynamicsQuantitative2024} the adsorption parameters of a flat wall were extrapolated to pores of other width and geometry. The adsorbed mass ratio was written as
\begin{equation}
r_\mathrm{am}=\left[1+\frac{\rho_\mathrm{f}}{\rho_\mathrm{a}}\left(\frac{d}{\tau H/2}-1\right)\right]^{-1},\qquad d>\frac{\tau H}{2},
\label{eq:ram}
\end{equation}
where $d$ is the pore width or diameter, $H$ is the total thickness of the adsorption layers on both walls (Table \mref{tab:params} of the main text), $\tau$ equals 2, 4 and 6 for slit, cylindrical and spherical pores, $\rho_\mathrm{f}$ is the density of the bulk phase and $\rho_\mathrm{a}=(\Gamma_1+\Gamma_2)/H$ is the mean density of the adsorbed phase, with $\Gamma_1$ and $\Gamma_2$ the adsorbed masses per unit projected (basal-plane) area on the two walls; these differ from $C_\mathrm{a}$ in Table \mref{tab:params} of the main text, which is normalised by the accessible surface area. Equation \eqref{eq:ram} is the special case $f_V=\tau H/(2d)$ of
\begin{equation}
r_\mathrm{am}=\left[1+\frac{\rho_\mathrm{f}}{\rho_\mathrm{a}}\left(\frac{1}{f_V}-1\right)\right]^{-1},
\label{eq:ramgen}
\end{equation}
where $f_V$ is the fraction of the pore volume lying within the adsorbed shell of thickness $H/2$ at each wall. The expression $f_V=\tau H/(2d)$ is a thin-shell approximation (surface-to-volume ratio times shell thickness). It is exact for a slit, but it overestimates $f_V$ for cylinders and spheres once the pore is only a few times wider than $H$, and it reaches unity at $d=2H$ (cylinder) and $d=3H$ (sphere). With the exact geometry,
\begin{equation}
f_V=\begin{cases}H/d & \text{slit},\\ 1-(1-H/d)^2 & \text{cylinder},\\ 1-(1-H/d)^3 & \text{sphere},\end{cases}\qquad d\ge H,
\label{eq:fv}
\end{equation}
and $f_V=1$ for $d\le H$, so that the pore is entirely occupied by the adsorbed phase when its width or diameter is $H$ in all three geometries. The pore size at which the thin-shell expression reaches full occupancy ($2H$ for cylinders and $3H$ for spheres, 6.1--17.0 nm for spheres across the 30 systems) is therefore an artefact of the linear approximation and is not used; the main text reports $H$ instead (2.0--5.7 nm; Table \ref{tab:perarea}), and Table \ref{tab:geometry} compares the two forms. Two further limitations apply to any extrapolation of this kind. The flat-wall parameters were obtained for pores 10--17 nm wide, so the overlap of the layers on two walls in narrower pores was not simulated, and the curved pores to which the cylindrical and spherical expressions refer are not a geometry that clay minerals form.

\begin{table}[H]
\centering
\caption{Fraction $f_V$ of the pore volume lying within the adsorbed shell, from the thin-shell approximation ($\tau H/(2d)$, limited to 1) and from the exact geometry (equation \eqref{eq:fv}), as a function of $d/H$.}
\label{tab:geometry}
\small
\begin{tabular}{@{}lcccccc@{}}
\toprule
 & \multicolumn{2}{c}{Slit} & \multicolumn{2}{c}{Cylinder} & \multicolumn{2}{c}{Sphere} \\
\cmidrule(lr){2-3}\cmidrule(lr){4-5}\cmidrule(lr){6-7}
$d/H$ & thin & exact & thin & exact & thin & exact \\
\midrule
1 & 1.00 & 1.00 & 1.00 & 1.00 & 1.00 & 1.00 \\
2 & 0.50 & 0.50 & 1.00 & 0.75 & 1.00 & 0.88 \\
3 & 0.33 & 0.33 & 0.67 & 0.56 & 1.00 & 0.70 \\
5 & 0.20 & 0.20 & 0.40 & 0.36 & 0.60 & 0.49 \\
10 & 0.10 & 0.10 & 0.20 & 0.19 & 0.30 & 0.27 \\
\bottomrule
\end{tabular}
\end{table}

\bibliographystyle{unsrtnat}
\bibliography{refs}